\documentclass[aps,twocolumn,preprintnumbers,prd,showpacs,amsmath,amssymb,10pt,nofootinbib,superscriptaddress]{revtex4-2}
\usepackage{graphicx}
\usepackage{amsmath}
\usepackage{bm}
\usepackage{mathrsfs}
\usepackage{dsfont}
\DeclareSymbolFont{bbgreek}{U}{bbold}{m}{n}
\DeclareMathSymbol{\bblambda}{\mathord}{bbgreek}{"15}
\usepackage{url}
\usepackage[font=small]{caption}
\usepackage[T1]{fontenc}
\usepackage[utf8]{inputenc}
\usepackage{xcolor}
\usepackage{hyperref}
\hypersetup{
  linktocpage,
  colorlinks  = true,
  urlcolor    = violet,
  linkcolor   = blue,
  citecolor   = purple
}
\usepackage{enumitem}
\setlist[itemize]{leftmargin=*}
\setlist[enumerate]{leftmargin=*}

\usepackage{comment}

\makeatletter
\protected\def\onecolumngrid{%
  \do@columngrid{one}{\@ne}%
  \let\set@footnotewidth\set@footnotewidth@one
}
\renewcommand\paragraph{\@startsection{paragraph}{4}{\z@}{1.5ex \@plus .3ex \@minus .2ex}{-1em}{\normalfont\normalsize\bfseries}}
\newcommand{\smlabel}[2]{\phantomsection\def\@currentlabel{#1}\label{#2}}
\makeatother

\DeclareMathAlphabet{\mathdss}{U}{DSSerif}{m}{n}
\newcommand{\bbi}{\mathdss{i}}
\newcommand{\bbj}{\mathdss{j}}
\newcommand{\xb}{\bar x}

\newcommand{\hb}{\bar h}
\newcommand{\jb}{\bar\jmath}
\newcommand{\cH}{\mathcal{H}}
\newcommand{\cA}{\mathcal{A}}
\newcommand{\cO}{\mathcal{O}}
\newcommand{\cL}{\mathscr{L}}
\newcommand{\bH}{\bm{\mathcal{H}}}

\newcommand{\bz}{\bm{z}}
\newcommand{\bU}{\bm{U}}
\newcommand{\bV}{\bm{V}}

\newcommand{\Ms}{\bm{s}}
\newcommand{\Mt}{\bm{t}}
\newcommand{\Mu}{\bm{u}}

\newcommand{\bPhi}{\bm{\Phi}}

\newcommand{\Z}{\mathbb{Z}}
\newcommand{\Zt}{\tilde{\mathbb{Z}}}
\newcommand{\E}{\mathbb{E}}
\newcommand{\one}{\mathds{1}}
\newcommand{\ah}{{\hat a}}
\newcommand{\bh}{{\hat b}}
\newcommand{\fbA}{[1_{\hat a_1}2_{\hat a_2}3_{\hat a_3}4_{\hat a_4}]}
\newcommand{\fbB}{[1_{\hat b_1}2_{\hat b_2}3_{\hat b_3}4_{\hat b_4}]}

\begin{document}

\preprint{UUITP--35/26}

\title{All tree-level correlators in AdS$_3\times$S$^3\times$K3 supergravity from 6d spinor helicity}

\author{Francesco Aprile}
\affiliation{Departamento de F\'isica Te\'orica \& IPARCOS, 
Facultad de Ciencias F\'isicas, Universidad Complutense, 28040 Madrid, Spain}

\author{Michele Santagata}
\affiliation{Department of Physics and Astronomy, Uppsala University, 75120 Uppsala, Sweden}

\author{Alexander Tyukov}
\affiliation{Mathematical Sciences and STAG Research Centre, 
University of Southampton, Highfield, Southampton SO17 1BJ, UK}

\begin{abstract}

We construct all tree-level four-point correlators of half-BPS operators in AdS$_3\times$S$^3\times$K3 supergravity, including operators with spin. We achieve this by defining a map that lifts the flat-space amplitudes of (2,0) supergravity to six-dimensional generating functions, which contain all Kaluza-Klein modes and make a hidden conformal symmetry manifest. The key ingredient is an AdS/CFT analogue of the spinor-helicity variables of flat space, in which the R-symmetry spinors of the boundary operators take the place of the helicity spinors. In this formalism, the scalar and vector operators of the graviton multiplet form a triplet under a hidden little group.

\end{abstract}

\maketitle

\section{Introduction}\label{sec:intro}
\vspace{-.1cm}
In holographic theories, scattering typically takes place in a 
spacetime of the form AdS$_{d_1}\times$S$^{d_2}$, where AdS and the sphere play distinct roles. 
For particles carrying large charges, however, this distinction becomes immaterial. 
In this regime, the scattering process is localised around the bulk 
point where the particle geodesics meet. Curvature effects then become 
subleading, and scattering takes place effectively in a $(d_1{+}d_2)$-dimensional flat space, 
where all directions are equivalent \cite{Aprile:2020luw}.
Away from this regime, at finite charges, one would expect this equivalence 
to be lost. Remarkably, there are exceptions \cite{Caron-Huot:2018kta,Rastelli:2019gtj,Alday:2021odx,Abl:2021mxo,Heslop:2023gzr,Rigatos:2024yjo,Huang:2024dxr}. 
In these cases,
tree-level correlators of \emph{scalar} superprimary operators
combine into a single generating function with a hidden
higher-dimensional conformal symmetry, first observed
in $\mathcal{N}=4$ super Yang-Mills theory \cite{Caron-Huot:2018kta}. This function is fixed by the flat-space amplitude, symmetry arguments, 
and basic knowledge of the spectrum of exchanged operators.
The extension to spinning superprimaries, however, has so far remained an open problem. For spinning particles, the flat-space amplitudes depend on their polarisations and are most elegantly written in spinor-helicity variables, but these have no obvious counterpart in
AdS$_{d_1}\times$S$^{d_2}$.
 This limitation is particularly significant beyond 
tree level, where determining quantum-gravity corrections using unitarity 
methods generally requires correlators involving spinning operators
as intermediate states.

The D1-D5 CFT with pure RR flux, dual to type IIB string 
theory on AdS$_3\times$S$^3\times$K3 \cite{Maldacena:1997re}, provides the simplest setting in 
which to address this problem. Its single-particle 
spectrum organises into the KK towers of the two multiplets of 
six-dimensional $(2,0)$  supergravity on AdS$_3\times$S$^3$ 
\cite{Deger:1998nm,deBoer:1998kjm}: the scalars $s^i_p$ 
belong to the tensor multiplets, while the graviton multiplet 
gives rise to both scalars $\sigma_p$ and vectors $v^{\pm}_p$. 
The hidden 6d conformal symmetry was identified for the tensor multiplets in 
\cite{Rastelli:2019gtj}. 
For the graviton multiplet, an important clue was provided in \cite{Giusto:2020neo}: 
the operators $\sigma_p$ and $v^{\pm}_p$ fit together into a self-dual 3-form 
in six dimensions, in terms of which the correlators of two tensors and 
two gravitons take a six-dimensional form. However, these approaches do 
not provide a systematic description of correlators involving spinning operators.

In this letter, we show that all tree-level four-point correlators 
on AdS$_3\times$S$^3$, including those involving four operators from 
the graviton multiplet, admit a simple and uniform description in terms
of six-dimensional generating functions. Moreover, we obtain these 
functions from the flat-space amplitudes of $(2,0)$  supergravity \cite{Heydeman:2018dje} 
through a map that we call \emph{the lift}. For scalars, the 
lift promotes the Mandelstam variables of the amplitudes to differential 
operators acting on a single scalar function. For the graviton multiplet, 
the lift is achieved by introducing an AdS/CFT analogue of the spinor-helicity 
brackets \cite{Cheung:2009dc}, in which the R-symmetry spinors of the 
boundary operators take the place of the helicity spinors. In this formalism, 
the operators $v^+_p$, $\sigma_p$, and $v^-_p$, with two-dimensional 
spins $+1$, $0$, and $-1$, respectively, secretly form a triplet 
under a hidden little group.

For the four-tensor correlator and the mixed correlator of two tensors and 
two gravitons, the lift is unique, so the six-dimensional form proposed 
in \cite{Giusto:2020neo} is determined by the flat-space amplitude alone. 
For four gravitons, a new feature appears: the lift yields a two-parameter 
family of generating functions, all sharing the same flat-space limit. 
We fix these two parameters by imposing constraints from the superconformal 
operator product expansion (OPE). Altogether, our results determine the 
complete set of tree-level four-point correlators of the theory, with 
external operators $s^i_p$, $\sigma_p$, and $v^{\pm}_p$.

\vspace{-.3cm}
\section{Four-point functions}\label{sec:4pt}
\vspace{-.1cm}
The single-particle spectrum on AdS$_3\times$S$^3$ 
organises into half-BPS multiplets of $PSU(1,1|2)_L\times PSU(1,1|2)_R$ \cite{Deger:1998nm,deBoer:1998kjm},
whose superprimaries are collectively denoted by
$
\cO_p\in\{s^i_p,\sigma_p,v^+_p,v^-_p\},
$ 
with $i$ a vector index of the $SO(n)$ flavour symmetry of the $n$ tensor multiplets ($n=21$ for K3). 
The quantum numbers $(h,j,\hb,\jb)$ under $SL(2)_L\times SU(2)_L\times SL(2)_R\times SU(2)_R$ are
\begin{align}\label{eq:qnumbers}
	s^i_p,\,\sigma_p:\ \big(\tfrac p2,\tfrac p2,\tfrac p2,\tfrac p2\big)\,,\quad
	v^\pm_p:\ \big(\tfrac{p\pm1}2,\tfrac{p\pm1}2,\tfrac{p\mp1}2,\tfrac{p\mp1}2\big)\,,
\end{align}
with $p\geq1$ for $s^i_p$, $v^\pm_p$ and $p\geq2$ for $\sigma_p$. 
The modes $v^\pm_1$ are the R-symmetry currents. 

An operator ${\cal O}_p$ inserted at $(z_i,\bar z_i)$ carries 
$SU(2)_L\times SU(2)_R$ R-symmetry indices, which are contracted with 
$\omega_i=(1,w_i)^{\rm T}$ and $\bar\omega_i=(1,\bar w_i)^{\rm T}$, 
respectively. We then collect each KK tower into a generating operator,
\begin{align}\label{eq:genops}
\bm{\cO}=\sum_{p}a^{p-1}\cO_p(z,\bar{z},w,\bar{w})\,,
\end{align}
where $\bm{\cO}\in\{\bm{s}^i,\bm{\sigma},\bm{v}^\pm\}$, and $a$ is a 
bookkeeping variable for the KK level.

A four-point correlator $\langle {\cal O}_{p_1}{\cal O}_{p_2}{\cal O}_{p_3}{\cal O}_{p_4} \rangle$, 
hereafter ${\cal C}_{{\cal O}_{p_1}{\cal O}_{p_2}{\cal O}_{p_3}{\cal O}_{p_4}}$, 
is a polynomial of fixed degree in the R-symmetry variables \cite{note:extremality}. 
Following \cite{Aprile:2025kfk}, we write it as
\begin{equation}\label{correlator_gen}
{\cal C} = 
{\cal G}_{\textrm{rational}} + (x-y)(\bar x-\bar{y})\cH\,,
\end{equation}
where $x=z_{12}z_{34}/(z_{13}z_{24})$ and $y=w_{12}w_{34}/(w_{13}w_{24})$ 
are the cross ratios, and similarly for $\bar x$, $\bar y$; ${\cal G}_{\textrm{rational}}$ is a rational function 
of them, and $\cH_{{\cal O}_{p_1}{\cal O}_{p_2}{\cal O}_{p_3}{\cal O}_{p_4}}$ 
is the so-called reduced correlator.
Similarly to \eqref{eq:genops}, 
we then introduce the generating function for the 
reduced correlators, 
\begin{align}\label{eq:gen_long}
	&\!\!\cH_{{\cal O}_{p_1}{\cal O}_{p_2}{\cal O}_{p_3}{\cal O}_{p_4}} =\\
    &|z_{13}|^2|z_{24}|^2|w_{13}|^2|w_{24}|^2\;
    \!\!\prod_{i=1}^{4}\oint\!\frac{da_i}{(2\pi i)a_i^{p_i}} \bH_{\bm{\cO}_1\bm{\cO}_2\bm{\cO}_3\bm{\cO}_4}\,,\notag
\end{align}
where  $z_{ij}=z_i-z_j$,
$w_{ij}=w_i-w_j$, $|z_{ij}|^2=z_{ij}\bar z_{ij}$ and $|w_{ij}|^2=w_{ij}\bar w_{ij}$. 
The generating function admits an expansion in $1/N$, where $c=6N$ is the central charge of the D1-D5 CFT. We work at leading order, i.e.~at tree level in supergravity, and drop the overall factor $1/N$. The tree-level generating function $\bH_{\bm{\cO}_1\bm{\cO}_2\bm{\cO}_3\bm{\cO}_4}$ will be the protagonist of this letter. 

\vspace{-.3cm}
\section{From flat space to AdS}\label{sec:map}
\vspace{-.1cm}

In this section we construct the \emph{lift}, i.e.~the map 
that takes a flat-space amplitude to the corresponding generating
function. 

Let us start with the six-dimensional interpretation of the 2d positions and the 
R-symmetry variables. Out of the R-symmetry spinors, 
one constructs a null 4-vector $t_i$, which can be written 
as a $2\times2$ matrix of vanishing determinant,
\begin{align}\label{eq:z6}
\begin{split}
	&t_i=a_i\,\omega_i\,\bar\omega_i^{\rm T}=a_i\begin{pmatrix}1&\bar w_i\\ w_i&w_i\bar w_i\end{pmatrix}.
\end{split}
\end{align}
This, together with the 2d position, provides six-dimensional coordinates, with distances
\begin{equation}
\bz_{ij}^2=|z_{ij}|^2+\det(t_i-t_j)=|z_{ij}|^2-a_ia_j\,|w_{ij}|^2\,.
\end{equation}
For scalars, the hidden 6d conformal symmetry of \cite{Rastelli:2019gtj} 
states that $\bH_{\bm{s}\bm{s}\bm{s}\bm{s}}$ depends on positions
and R-symmetry variables only through the $\bz_{ij}^2$. 
It is usually phrased in terms of a seed correlator, the lowest-charge one, 
whose 2d distances $|z_{ij}|^2$ are promoted to the 6d distances $\bz_{ij}^2$ 
to obtain $\bH_{\bm{s}\bm{s}\bm{s}\bm{s}}$. 
Here we take a slightly different point of view, which will later extend 
naturally to the graviton multiplet: the seed is  the flat-space amplitude 
of four tensors,
\begin{equation}\label{eq:A40}
\cA_{4,0}
=-\frac{\delta^{i_1i_2}\delta^{i_3i_4}}{s}-\frac{\delta^{i_1i_4}\delta^{i_2i_3}}{t}-\frac{\delta^{i_1i_3}\delta^{i_2i_4}}{u}\,,
\end{equation}
where $s_{12}=s_{34}=s$, $s_{14}=s_{23}=t$, $s_{13}=s_{24}=u$ and $s+t+u=0$,
promoted to an operator by replacing the Mandelstam variables with differential operators in the 6d distances,
\begin{align}\label{eq:shat}
        s_{ij}^{-1}\mapsto\hat s_{ij}^{-1}\equiv\frac12\Big(\frac{\partial}{\bz_{ij}^2\,\partial\bz_{kl}^2}+\frac{\partial}{\bz_{kl}^2\,\partial\bz_{ij}^2}\Big)\,,
\end{align}
with $k$, $l$ the other two points, so that $\hat s_{ij}=\hat s_{kl}$, and
$\hat s=\hat s_{12}$, $\hat t=\hat s_{14}$, $\hat u=\hat s_{13}$.
The promoted amplitude then gives directly
\begin{equation}\label{hiddentensors}
\bH_{\bm{s}\bm{s}\bm{s}\bm{s}}
=\cA_{4,0}
(\hat s,\hat t,\hat u)\,\bPhi(\bz_{ij}^2)\,,
\end{equation}
where $\bPhi$ is the crossing-symmetric box function, 
\begin{equation}\label{eq:Phi}
\bPhi=\oint\!\frac{d\Ms\,d\Mt}{(2\pi i)^2}\,(\bz_{12}^2\bz_{34}^2)^{\Ms}(\bz_{14}^2\bz_{23}^2)^{\Mt}(\bz_{13}^2\bz_{24}^2)^{\Mu}\;\bm{\Gamma}\,,
\end{equation}
with $\bm{\Gamma}=\Gamma[-\Ms]^2\,\Gamma[-\Mt]^2\,\Gamma[-\Mu]^2$ and $\Ms+\Mt+\Mu=-1$.
Our formulation of $\bH_{\bm{s}\bm{s}\bm{s}\bm{s}}$ in \eqref{hiddentensors}
is equivalent to the generating function of \cite{Rastelli:2019gtj}, and 
reproduces the four-tensor correlators obtained in \cite{Giusto:2020neo,
Giusto:2018ovt,Giusto:2019pxc}. 

The flat-space amplitudes with external gravitons are more 
involved than \eqref{eq:A40}: they are polynomials in the spinor-helicity 
brackets with poles in $s$, $t$, $u$. To construct their lift, 
we proceed in two steps: 
we first define Mandelstam operators more generally, 
and then we identify the lift of the brackets.

\paragraph{Mandelstam operators.}\phantomsection\label{sec:mandel}
For a monomial $1/(s^at^bu^c)$ with $a,b,c\ge0$, we define the lift
\begin{align}\label{eq:Dabc}
    \cL\Big[\frac{1}{s^at^bu^c}\Big]=\hat s^{-a}\,\hat t^{-b}\,\hat u^{-c}\,\bPhi(\bz^2_{ij})\,,
\end{align}
so that \eqref{hiddentensors} reads
$\bH_{\bm{s}\bm{s}\bm{s}\bm{s}}=\cL[\cA_{4,0}]$.
The reason for this definition is clearest in Mellin space, where 
the Mandelstam operators are mapped to Pochhammer symbols. 
With $n\equiv a+b+c$,
\begin{equation}\label{eq:Dabc_M}
\!\!\cL\Big[\frac{1}{s^at^bu^c}\Big]=\!\oint\!\!\frac{d\Ms\,d\Mt}{(2\pi i)^2}  \frac{   (\bz_{12}^2\bz_{34}^2)^{\Ms}(\bz_{14}^2\bz_{23}^2)^{\Mt} (\bz_{13}^2\bz_{24}^2)^{\Mu} }{ (\Ms+1)_a\,(\Mt+1)_b\,(\Mu+1)_c}
 \,\bm{\Gamma}\,,
\end{equation}
with the same $\bm{\Gamma}$, where now $\Ms+\Mt+\Mu=-n-1$; we also 
write $\Ms_{12}=\Ms_{34}=\Ms$, $\Ms_{14}=\Ms_{23}=\Mt$, $\Ms_{13}=\Ms_{24}=\Mu$.
Note that the Mandelstam operators encode a non-trivial fact about the 
spectrum: the massless pole $1/s$ becomes a simple pole at $\Ms=-1$, just 
below the double poles of $\bm{\Gamma}$. In the CFT, 
the former accounts for the exchange of single-particle operators, while 
the latter correspond to double-trace operators \cite{Penedones:2010ue,Costa:2012cb}. 

The lift \eqref{eq:Dabc} is defined on the polynomial algebra 
generated by $s^{-1}$, $t^{-1}$, $u^{-1}$, in which $s+t+u=0$ 
becomes the relation $1/(st)+1/(tu)+1/(us)=0$. The lifted relation is
\begin{equation}\label{purepoles}
    \big(\hat s^{-1}\hat t^{-1}+\hat t^{-1}\hat u^{-1}+\hat u^{-1}\hat s^{-1}\big)\bPhi=\frac{1}{\prod_{i<j}\bz_{ij}^2}\,.
\end{equation}
Hence the lift is unique only up to rational terms, i.e.~polynomials 
in $\hat s^{-1},\hat t^{-1},\hat u^{-1}$ acting on $\prod_{i<j}\bz_{ij}^{-2}$, 
which have vanishing Mellin amplitude. Nevertheless, the
rational terms of the full correlator \eqref{correlator_gen}  
can be uniquely reconstructed from the half-BPS OPE and a 
contour prescription that takes the unitarity bound into account. 
In the following, we understand the action of the Mandelstam 
operators in Mellin space, where the rational terms are absent.

\paragraph{Spinor helicity in 6d: flat space.}
The little group of a massless momentum
is $SU(2)\times SU(2)$, and the polarisations are built
from helicity spinors of $SO(5,1)\simeq SU^*(4)$ \cite{Cheung:2009dc}.
The $(2,0)$ theory is chiral; therefore the polarisations of the lowest 
components of the supermultiplet, which we consider in this letter, 
use only one of the two possible chiralities. 
We write these spinors as $\tilde\lambda_{i,A\ah}$, with a chiral 
spinor index $A=1,\dots,4$ and an index $\ah=1,2$ of one of the two $SU(2)$'s,
the little-group index. A massless momentum is an antisymmetric
bispinor $q_{i,AB}$, and it factorises into these spinors,
\begin{equation}\label{eq:flat_shv}
q_{i,AB}=\epsilon^{\ah\bh}\tilde\lambda_{i,A\ah}\tilde\lambda_{i,B\bh}\,,\qquad q_i^{AB}\tilde\lambda_{i,B\ah}=0\,,
\end{equation}
where $q_i^{AB}=\frac12\epsilon^{ABCD}q_{i,CD}$. 
Each leg of the graviton multiplet   carries the polarisation 
$\tilde\lambda_{i,A\ah}\tilde\lambda_{i,B\bh}+\tilde\lambda_{i,A\bh}\tilde\lambda_{i,B\ah}$, 
up to normalisation (Supplemental Material~\ref{app:flat}). 
The three polarisations are labelled by the symmetric pair 
$(\ah\bh)$, a triplet of the little-group $SU(2)$.  The amplitudes 
are built from the Mandelstam variables $s_{ij}={\rm Pf}(q_i+q_j)$ 
and from the brackets
\begin{equation}\label{eq:flat_br}
[i_{\ah_i}|q_k|j_{\ah_j}]=\tilde\lambda_{i,A\ah_i}\,q_k^{AB}\,\tilde\lambda_{j,B\ah_j}\,,
\end{equation}
which link one spinor of leg $i$ and one of leg $j$ through the momentum of another leg $k$.

\paragraph{Spinor helicity in 6d: AdS$_3\times$S$^3$.}\phantomsection\label{sec:spinors}
We first identify the spinors. To this end, note that under 
the subgroup $U(1)\times SU(2)_L\times SU(2)_R$ of the 6d rotations 
that keeps a 2-plane and its orthogonal 4-space apart,
the chiral spinor index $A=1,\dots,4$ splits into two blocks,
$\mathbf4\to(\mathbf2,\mathbf1){\scriptstyle+\frac12}
\oplus(\mathbf1,\mathbf2){\scriptstyle-\frac12}$. 
Thus on the AdS side we identify the $U(1)$ factor with the 2d 
rotations and $SU(2)_L\times SU(2)_R$ with the R-symmetry, and 
at each point we place the R-symmetry spinors, one in each block, 
\begin{align}\label{eq:shv}
    \bblambda_{i,1}=\sqrt{a_i}\begin{pmatrix}\omega_i\\0\end{pmatrix},
    \qquad \bblambda_{i,2}=\sqrt{a_i}\begin{pmatrix}0\\ \bar\omega_i\end{pmatrix}.
\end{align}
As we will see below, the $\bblambda_{i,\ah}$ are 
helicity spinors of $t_i$, and $\ah$ is a little-group index.
We now write the full point $(z_i,\bar z_i,t_i)$ of \eqref{eq:z6} as a bispinor,
\begin{align}\label{eq:Zmat}
    \Z_i=\begin{pmatrix}\bar z_i\,\epsilon 
    & i\epsilon\,t_i\,\epsilon^{\rm T}\\[2pt] -i\epsilon\,t_i^{\rm T}\epsilon^{\rm T} & z_i\,\epsilon\end{pmatrix},
\end{align}
with $\epsilon=\big(\begin{smallmatrix}0&1\\-1&0\end{smallmatrix}\big)$.
It obeys ${\rm Pf}\,\Z_i=|z_i|^2$, and its null part, at $z_i=0$,
gives the matrix $\mathbb{T}_i$ built from the spinors:
\begin{align}\label{eq:shv_t}
        \mathbb{T}_i^{AB}=-i\,\epsilon^{\ah\bh}\,\bblambda^A_{i,\ah}\bblambda^B_{i,\bh}\,,\qquad
        \mathbb{T}_{i,AB}\,\bblambda^B_{i,\ah}=0\,,
\end{align}
with $\mathbb{T}_{i,AB}=\frac{1}{2}\epsilon_{ABCD}\mathbb{T}_{i}^{CD}$.
An $SU(2)$ rotation of $(\bblambda_{i,1},\bblambda_{i,2})$ leaves both $t_i$ 
and $\mathbb{T}_i$ invariant. However, it mixes 
$\omega_i$ and $\bar\omega_i$, so it lies outside 
$U(1)\times SU(2)_L\times SU(2)_R$ and is not a symmetry of the D1-D5 CFT.

The separations $\Z_{ij}=\Z_i-\Z_j$ obey
\begin{equation}
{\rm Pf}\,\Z_{ij}=\bz_{ij}^2\,,\qquad \Z_{ij}\Zt_{ij}=\bz_{ij}^2\,\one\,,
\end{equation}
where the dual of an antisymmetric $4\times4$ matrix $m$ is 
$\tilde m^{AB}=-\frac12\epsilon^{ABCD}m_{CD}$.
More generally, a conformally covariant chain connecting 
points $i$ and $j$, and visiting other points,  has the form 
\begin{equation}\label{chainfirst}
\Z_{ik_1}\Zt_{k_1k_2}\Z_{k_2k_3}\cdots\Zt_{k_{2n-1}k_{2n}}\Z_{k_{2n}j}\,.
\end{equation}
Under a conformal transformation such a chain transforms 
only  at its ends, up to a scalar factor
at the points in between (Supplemental Material~\ref{app:cov}). 
At four points, any chain from $i$ to $j$,  of any length, 
can be expressed as a combination of $\Z_{ij}$ and chains 
involving three matrices \cite{footnotechains}. Thus, between 
$i$ and $j$, with $k$ and $l$ the other two points, the independent chains are
\begin{equation}\label{eq:chainK}
\Z_{ij}\,,\qquad 
\Z_{i;kl;j}\equiv\Z_{ik}\Zt_{kl}\Z_{lj}\,.
\end{equation}
Note that the chain that visits $l$ before $k$ is not new, since
$\Z_{i;kl;j}+\Z_{i;lk;j}=-\bz_{kl}^2\,\Z_{ij}$. 

For the contraction of two spinors at 
$i$ and $j$ with a $4\times4$ matrix $\mathbb{B}_{ij}$ we use the
notation $[\bbi_{\ah_i}|\mathbb{B}_{ij}|\bbj_{\ah_j}]=
\bblambda_{i,\ah_i}^{\rm T}\mathbb{B}_{ij}\,\bblambda_{j,\ah_j}$.
The labels $\bbi$, $\bbj$ distinguish these AdS$_3\times$S$^3$ brackets from the flat brackets $[i|q_k|j]$ of \eqref{eq:flat_br},
contracted with the flat spinors $\tilde\lambda_{i,A\ah}$. 
For numbered points we simply write, e.g.,~$[3|\Z_{34}|4]$.
Although the $\bblambda_{i,\ah}$ carry an upper index, for which the
standard literature \cite{Cheung:2009dc,Elvang:2013cua} prefers angle brackets, 
we use square brackets because, as we shall see in the flat-space limit, 
the AdS$_3\times$S$^3$ brackets reduce to the flat square brackets, 
with $\ah$ becoming the little-group index of the flat-space amplitude.

\paragraph{The balanced bracket.}\phantomsection\label{sec:lift} 
We now look for the lift of the flat bracket \eqref{eq:flat_br}. 
In flat space, the bracket between
legs $i$ and $j$ can be written in several ways. Momentum 
conservation gives $q_k+q_l=-q_i-q_j$, and the
Dirac equation in \eqref{eq:flat_shv} gives $[i|q_i|j]=[i|q_j|j]=0$; 
together with the antisymmetry of $q_k$, this implies 
\begin{align}\label{eq:K}
[i|q_l|j]=-[i|q_k|j]\,,\qquad [j|q_k|i]=-[i|q_k|j]\,.
\end{align}
So each pair of legs carries a single bracket up to a sign, and the same must hold for its lift.

A single chain $[\bbi|\Z_{i;kl;j}|\bbj]$ does not obey \eqref{eq:K}, 
because $\Z_{i;kl;j}$ and $\Z_{i;lk;j}$ add up to
$-\bz_{kl}^2\,\Z_{ij}$ and not to zero (Supplemental Material~\ref{app:cov}). 
We therefore need a combination of the two chains that is odd under $k\leftrightarrow l$.
There are many, but only one will turn out to have the correct flat-space limit. 
It is
\begin{align}\label{eq:hat}
 \cL\big[\,[i|q_k|j]\,\big] = -\frac{\hat s_{il}[\bbi|\Z_{i;kl;j}|\bbj]-\hat s_{ik}[\bbi|\Z_{i;lk;j}|\bbj]}{\hat s_{kl}}\,,
\end{align}
and we call it the \emph{balanced bracket}. In flat space, 
where $s_{ik}+s_{il}=-s_{kl}$, the same combination of $[i|q_k|j]$ 
and $[i|q_l|j]$ reduces identically to $[i|q_k|j]$.

\paragraph{The lift.}\phantomsection\label{sec:liftlift}
To lift a flat-space amplitude, we replace every bracket
by \eqref{eq:hat}, apply $\cL$ as in \eqref{eq:Dabc_M}, and expand the products.
The balanced brackets bring $\hat s_{il}$ and $\hat s_{ik}$ into the numerator, while \eqref{eq:Dabc}
defines only negative powers of the Mandelstam operators. As we show below, in the amplitudes
these numerators can always be traded for poles, so that only \emph{pure poles} are left.
The result has the form
\begin{align}\label{eq:structure}
	\bH_{(\ah_i\bh_i)}\!=\!\!\!\!\sum_{\alpha,\beta,\gamma\ge0}\!\!\!\!C_{\alpha\beta\gamma}(\Z)\;
   \frac{1}{ \hat{s}^{\alpha}\hat{t}^{\beta}\hat{u}^{\gamma}}\bPhi\,,
\end{align}
where  
$C_{\alpha\beta\gamma}(\Z)$ is a sum of products of AdS brackets, 
and  $(\ah_i\bh_i)\equiv(\ah_1\bh_1)(\ah_2\bh_2)(\ah_3\bh_3)(\ah_4\bh_4)$
are the little-group indices of the four legs. At a tensor
point the pair is replaced by the flavour index of the tensor.
At a graviton point the three operators are the symmetric
combinations
\begin{align}\label{eq:pols}
    \bm{v}^+=(11)\,,\quad \bm{\sigma}=\tfrac{1}{\sqrt2}\big[(12)+(21)\big]\,,\quad \bm{v}^-=(22)\,,
\end{align}
which the hidden symmetry rotates into each other.

Consider a term of the flat-space amplitude, 
for example $[1|q_3|2]^{m_s}[2|q_4|3]^{m_t}[3|q_2|1]^{m_u}/(s^at^bu^c)$. In general, $m_s$, $m_t$ and $m_u$ count the brackets of the $s$, $t$ and $u$ channels, the channel of $[i|q_k|j]$ being that of the pair $(ij)$.
The pure-pole rewriting of the lift relies on two physical facts.
First, the amplitudes have mass dimension $-2$, and each bracket and each
Mandelstam variable has dimension $2$. Therefore $a+b+c=m_s+m_t+m_u+1\equiv n$.
Second, there is a bound on $a$, $b$, $c$ separately. The brackets
obey $\det_{\ah,\bh}\,[i_\ah|q_k|j_\bh]=s_{ik}s_{jk}$, so as $s\to0$ the
brackets of the $s$ channel stay finite,
while those of the $t$ and $u$ channels vanish,
each counting as $\sqrt{s}$. A tree amplitude has at
most a simple pole at $s=0$, from a single-particle exchange, 
so, if terms do not cancel against each other,
\begin{align}\label{eq:polebound}
        a\leq1+\tfrac{1}{2}(m_t+m_u)\,,
\end{align}
and likewise for $b$ and $c$. The four-point amplitudes of 
tensors and gravitons satisfy this bound term by term.
Now apply $\cL$ using \eqref{eq:hat}. The $\hat s_{il}/\hat s_{kl}$ of the balanced brackets 
have degree zero, 
so the exponents of $\hat s,\hat t,\hat u$ change but the total degree 
is unchanged, equal to $-n$. Each bracket of the $s$ channel 
introduces a $\hat{s}^{-1}$ and numerators in $\hat{t}$ or $\hat{u}$.  
Therefore the power of $\hat{s}^{-1}$ is at most $a+m_s\le1+\frac12(m_t+m_u)+m_s\le n$,
and likewise in the other channels. Hence no 
exponent is below $-n$.
It follows that every monomial generated by the lift 
has at most one Mandelstam operator in the numerator,
say $(\hat{s}_{ij})^{r}$, while the other two, $\hat{s}_{jk}$ and $\hat{s}_{ki}$,
each appear in the denominator with power at least $r$.
Using \eqref{purepoles}, every such monomial
can be reduced to a pure-pole form where 
the Mandelstam operators are well defined. 

\vspace{+.3cm}
\section{Tree-level correlators}\label{sec:corr}
\vspace{-.1cm}
Denoting by $\cA_{n,m}$ the flat-space amplitude of $n$ tensor and $m$ 
graviton multiplets \cite{Heydeman:2018dje}, stripped of the supersymmetry 
factor $\delta^8(Q)$, we are interested in
\begin{align}\label{eq:amps}
\begin{split}
    \cA_{2,2}&=-\delta^{i_1i_2}\,\frac{[3_{(\ah_3}|q_1|4_{(\ah_4}]\,[3_{\bh_3)}|q_2|4_{\bh_4)}]}{stu}\,,\\[6pt]
    \cA_{0,4}&=-\frac{1}{(stu)^2}\sum_{c=s,t,u}c\,P_c(\ah)\,P_c(\bh)\,,
\end{split}
\end{align}
where
\begin{align}\label{eq:Pc}
P_s(\ah)=[1_{\ah_1}|q_3|2_{\ah_2}]\,[3_{\ah_3}|q_1|4_{\ah_4}]\,,
\end{align}
with $P_t=P_s|_{2\leftrightarrow4}$ and
$P_u=P_s|_{2\leftrightarrow3}$ by crossing.
Each graviton leg $i$ carries two little-group indices, $\ah_i$ and $\bh_i$,
and both amplitudes are symmetrised with unit weight in each pair $(\ah_i\bh_i)$.

\paragraph{Two tensors and two gravitons.} \phantomsection\label{sec:twottwog}
Our proposal is that the correlators are obtained from $\bH^{i_1i_2}_{\bm{s}\bm{s}\bm{\cO}\bm{\cO}'}=\cL[\cA_{2,2}]$ 
which we rewrite in pure poles as follows:
\begin{widetext}
\begin{equation}\label{eq:master}
    \bH_{(\ah_3\bh_3)(\ah_4\bh_4)}^{i_1i_2}
     =-\delta^{i_1i_2}\bigg[\bz_{12}^4\,[3_{(\ah_3}|\Z_{34}|4_{(\ah_4}]\,[3_{\bh_3)}|\Z_{34}|4_{\bh_4)}]\,\frac{1}{\hat s^3} +
     \Big([3_{(\ah_3}|\Z_{3;12;4}|4_{(\ah_4}]\,[3_{\bh_3)}|\Z_{3;12;4}|4_{\bh_4)}]\,\frac{1}{\hat s^2\hat u}+(1\leftrightarrow2)\Big)\bigg]\bPhi\,,
\end{equation}
\end{widetext}
The term with $1/\hat s^3$ collects four contributions, which add up to a single product because
$[3|\Z_{3;12;4}|4]+[3|\Z_{3;21;4}|4]=-\bz_{12}^2\,[3|\Z_{34}|4]$, 
see \eqref{eq:chainK}. This has no flat-space counterpart, since
$[3|q_1|4]+[3|q_2|4]=0$ by \eqref{eq:K}.
More details are given in Supplemental Material~\ref{app:lift}, together with
the components for the different graviton modes. Of these, only $\bH_{\bm{s}\bm{s}\bm{\sigma}\bm{\sigma}}$ 
was known \cite{Giusto:2020neo,Wen:2021lio,Behan:2024srh,Aprile:2025kfk},
and our result reproduces it. 

Interestingly, one can check that 
the bound \eqref{eq:polebound} coincides with the unitarity bound in the CFT. 
The intuition is that a pole
of order $r$ in $s_{ij}$ becomes $r$ Mellin poles, at $\bm{s}_{ij}=-1,\ldots,-r$; the chains, which scale 
like positive powers of $\bz_{ij}^2\bz_{kl}^2$, can cancel some of them, 
and the bound says that none is left below the lowest allowed exchange.

\paragraph{Four gravitons.}\phantomsection\label{sec:wwww} 
The flat-space amplitude is naturally expressed in terms of the four-bracket
$[1_{\ah_1}2_{\ah_2}3_{\ah_3}4_{\ah_4}]=\epsilon^{ABCD}\tilde
\lambda_{1,A\ah_1}\tilde\lambda_{2,B\ah_2}\tilde\lambda_{3,C\ah_3}
\tilde\lambda_{4,D\ah_4}$ \cite{Heydeman:2018dje}.  
Unlike the brackets $[i|q_k|j]$, which link two legs through a momentum,
the four-bracket contracts all four spinors with $\epsilon^{ABCD}$. 
Such a contraction of spinors at four distinct points is not conformally 
covariant in AdS (see Supplemental Material~\ref{app:cov}): it admits neither a chain 
representation nor a direct lift. 
Because of the Pfaffian identity $sP_s+tP_t+uP_u=0$, the four-bracket can 
be written in terms of products of brackets in infinitely many ways, which 
are equivalent in flat space but whose lifts are not (Supplemental Material~\ref{app:flat}). 
Therefore a convenient way to proceed is to lift 
the most general form of $\cA_{0,4}$ that is quadratic in the $P_c$:
\begin{align}\label{eq:wwww_M}
\begin{split}
	\bH_{(\ah_i\bh_i)}&=\sum_{c,c'=s,t,u}M_{cc'}(\hat s,\hat t,\hat u)\,\hat P_c(\ah)\,\hat P_{c'}(\bh)\,\bPhi\,,\\
	M_{cc'}&=-\delta_{cc'}\,\frac{c}{(stu)^2}+c\,g_{c'}(s,t,u)\,,
\end{split}
\end{align}
symmetrised in each pair $(\ah_i\bh_i)$, where $\hat P_c$ is $P_c$ with 
each bracket replaced by its balanced bracket \eqref{eq:hat}, and the 
factor $c$ is the Mandelstam variable of the channel $c$. The first 
term of $M_{cc'}$ gives $\cA_{0,4}$ in \eqref{eq:amps}. The second vanishes 
in flat space because it contains $sP_s+tP_t+uP_u$ as a factor: it is 
$\sum_cc\,P_c(\ah)\,\sum_{c'}g_{c'}P_{c'}(\bh)$. By Bose symmetry $g_t$ and $g_u$ follow
from $g_s$ by crossing, and $g_s$ is symmetric under $t\leftrightarrow u$. 
The ansatz thus contains a single unknown rational function of $s$, $t$, $u$. 
By contrast, a general covariant correlator would contain 52 unknown functions 
of the 6d cross ratios, as we show in Supplemental Material~\ref{app:boot}.

We require that every term of the flat-space expression in \eqref{eq:wwww_M}
obeys the pole bound \eqref{eq:polebound}, as the terms of the flat-space amplitude 
${\cal A}_{0,4}$ do, and this leaves very little freedom. 
Each term of \eqref{eq:wwww_M} contains four brackets, so
$M_{cc'}$ has degree $-5$ and $g_c$ has degree $-6$. 
In $P_s(\ah)P_s(\bh)$ all four brackets belong to the $s$ channel, 
$m_s=4$ and $m_t=m_u=0$, so $M_{ss}$ has at most a simple pole at $s=0$ 
and triple poles at $t=0$ and $u=0$. Since $g_s$ enters $M_{ss}$ as $s\,g_s$, it is of
the form $N(s,t,u)/(s^2t^3u^3)$, where the numerator has degree 2 and 
is symmetric under $t\leftrightarrow u$, i.e.\ it is a combination of $tu$
and $s^2$. With crossing, this gives
\begin{align}\label{eq:g_family}
	g_c=\frac{1}{(stu)^2}\Big(\mu_1+\mu_2\,\frac{c^3}{stu}\Big)\,,
\end{align}
and all the other entries of $M_{cc'}$ then satisfy the bound as well. Only two constants are left.

By construction the $\mu_i$ are invisible in flat space. They are fixed by 
the consistency of the  OPE at fixed charges: in each $SU(2)_L\times SU(2)_R$ 
representation, between the unitarity bound (included) and the double-trace 
threshold (excluded), only the half-BPS single-particle multiplets allowed 
by the selection rules can contribute. This gives the unique solution
\begin{equation}\label{eq:mu_sol}
	\mu_1=\frac7{10}\,,\qquad \mu_2=\frac1{10}\,.
\end{equation}
For the details, see Supplemental Material~\ref{app:boot}. 
Our solution passes several consistency checks: 
we recover the cubic couplings of \cite{Behan:2024srh}, 
and the $\bm{\sigma}\bm{\sigma}\bm{\sigma}\bm{\sigma}$
component of \eqref{eq:wwww_M} reproduces the correlators 
of \cite{Behan:2024srh,Aprile:2025kfk} at all KK levels. 

After symmetrisation only $M_{(cc')}=\frac12(M_{cc'}+M_{c'c})$ contributes. 
With \eqref{eq:mu_sol}, $M_{(ss)}=(s^2-3tu)/(10\,s\,t^3u^3)$ and 
$M_{(tu)}=-(3s^2+tu)/(10\,s^3t^2u^2)$, and the other entries follow from crossing.
In Supplemental Material~\ref{app:lift} we show how one term is lifted
in practice.

\paragraph{A unique lift of the four-graviton amplitude.}\phantomsection\label{sec:traceless}
We end this section with an observation on the values \eqref{eq:mu_sol}. 
The flat-space amplitude $\cA_{0,4}$ in \eqref{eq:amps} is quadratic in the $P_c$, 
and each $P_c$ is a product of two brackets. 
After symmetrising each pair $(\hat a_i\hat b_i)$, it becomes a quartic 
polynomial in the six brackets
\begin{equation}
Y=\big([1|q_3|2],[3|q_1|4],[1|q_3|4],[3|q_1|2],[1|q_2|3],[2|q_1|4]\big)\,.
\end{equation}
We define the norm $Y\cdot Y=sP_s+tP_t+uP_u$, so that the Pfaffian 
identity becomes the statement that $Y$ is null.
We write the flat-space amplitude as
\begin{equation}
\cA_{0,4}=M_{IJKL}Y^IY^JY^KY^L,
\end{equation}
where the symmetric tensor $M_{IJKL}$ is fixed only up to its trace $M^I{}_{IKL}$, with 
the index raised by the metric of $Y\cdot Y$. This is exactly the freedom 
left by the Pfaffian identity: changing the trace adds a term proportional to 
$Y\cdot Y$, as the second term of $M_{cc'}$ in \eqref{eq:wwww_M} does, and 
every such term is a change of the trace. In AdS$_3\times$S$^3$ the lift 
of $Y\cdot Y$ does not vanish, and the trace is fixed by the bootstrap: 
remarkably, $M_{IJKL}$ is traceless if and only if $\mu_1$ and $\mu_2$ take the values \eqref{eq:mu_sol}.

\vspace{-.3cm}
\section{The flat-space/large-p limit}\label{sec:checks}
\vspace{-.1cm}

To see scattering in six dimensions from the D1-D5 CFT, 
we take the charges $p_i$ to be  large \cite{Aprile:2020luw}. 
At fixed charges the momenta along S$^3$ are negligible 
compared with those along  AdS$_3$, yielding an effectively 
three-dimensional flat-space limit \cite{Penedones:2010ue}. 
At large charges, instead, AdS$_3$ and S$^3$ enter on an equal footing. 

The correlators $\cH_{{\cal O}_{p_1}{\cal O}_{p_2}{\cal O}_{p_3}{\cal O}_{p_4}}$
are obtained by integrating the 
generating function \eqref{eq:structure}, i.e.~a sum of products 
of brackets and Mellin integrals, 
over $\prod_i da_i/a_i^{p_i}$ as prescribed in \eqref{eq:gen_long}. 
The full integrand, involving the variables $a_i$, $\Ms$, $\Mt$, can be written in terms of the exponential of an effective action,
\begin{equation}
S_{\rm eff}=\log \bigg[ \prod_{i<j}(\bz_{ij}^2)^{\Ms_{ij}} \prod_ia_i^{-p_i}\;\bm{\Gamma}\,\bigg]\,,
\end{equation}
where we recall that $\bz_{ij}^2=|z_{ij}|^2-a_ia_j|w_{ij}|^2$. 

The large-$p_i$ regime admits a non-trivial saddle-point approximation 
when $\Ms,\Mt$ scale with $p_i$, while the $a_i$ stay finite. 
In this regime, both the Mellin amplitude and the chains 
can be treated as insertions, since shifts of the Mellin variables are subleading and the chains are polynomials of bounded degree in the $a_i$. They do not move the saddle, and $S_{\rm eff}$ is 
common to all the terms in \eqref{eq:structure}. 
At the saddle point, denoted by $\Ms^{\bullet},\Mt^{\bullet},a_i^{\bullet}$, 
one can show that the equations imply  
\begin{equation}\label{eq:det0}
\det_{ij}[\bz_{ij}^2]\Big|_{a=a^{\bullet}}=0,\qquad \Ms^\bullet_{ij}=-\alpha_i\alpha_j\,\bz_{ij}^2\Big|_{a=a^{\bullet}}\,,
\end{equation}
where the vector $\alpha_i$ spans the kernel of the matrix $\bz_{ij}^2(a^{\bullet})$. 
Because of this, $\sum_{j} \Ms^\bullet_{ij}=0$, i.e.~the $\Ms^\bullet_{ij}$ 
are Mandelstam invariants of a massless scattering process.
But which process? 

To understand this, note that the same saddle can be read in position space,
 where $\bPhi$ has the structure of a contact Witten diagram written in
terms of four bulk-to-boundary propagators. The saddle therefore describes four null geodesics that leave the boundary points and meet at a bulk point. The boundary points are 
$\Z_i^\bullet\equiv\Z_i(a^\bullet)$, i.e.~\eqref{eq:Zmat} with
$t_i=a_i^\bullet\,\omega_i\bar\omega_i^{\rm T}$. Since AdS$_3\times$S$^3$ 
is conformally flat in the coordinates $(z,\bar z,t)$, its null
geodesics are null lines, and the bulk point follows from elementary geometry. 
The point ${\bf X}^\bullet$, where the four geodesics meet, lies on all four light
cones,
\begin{equation}\label{eq:cones}
        {\rm Pf}\big(\Z_i^\bullet-{\bf X}^\bullet\big)=0\,,\qquad i=1,\dots,4\,.
\end{equation}
The bulk point is the one at which the four particles scatter, so 
their momenta point along the null directions and their Mandelstam
invariants are fixed by \eqref{eq:det0}:
\begin{equation}\label{eq:bulk_p}
        q_i=\alpha_i\big(\Z_i^\bullet-{\bf X}^\bullet\big)\,,\qquad \Ms^\bullet_{ij}={\rm Pf}(q_i+q_j)\,.
\end{equation}
In addition, momentum is conserved, $\sum_iq_i=0$: this is the saddle-point equation 
for the position of the vertex in the Witten
diagram. With this, the bulk point is
\begin{equation}\label{eq:bulkpoint}
        {\bf X}^\bullet=\frac{\sum_i\alpha_i\,\Z_i^\bullet}{\sum_i\alpha_i}\,.
\end{equation}
The light-cone conditions \eqref{eq:cones} then hold automatically, 
precisely because $\alpha_i$ spans the kernel of $\bz^2_{ij}(a^{\bullet})$. 

\paragraph{Spinors at the bulk point.}
The momenta $q_i$ are null, so they have helicity spinors. 
Indeed, using \eqref{eq:shv_t}, the flat-space relations in \eqref{eq:flat_shv} are solved by
\begin{equation}
  \tilde\lambda_{i,A\ah}=\frac{q_{i,AB}\,\bblambda^B_{i,\ah}}{\sqrt{\kappa_i}}\,,
\end{equation}
where $\kappa_i$ is a normalisation \cite{footnotenormalization}. 
The role of $\bblambda_{i,\ah}$ is clear: it is a spinor of $t_i$ 
at the boundary, and the separation $\Z_i^\bullet-{\bf X}^\bullet\propto q_i$ 
carries it to the bulk point, where it becomes a spinor of $q_i$. The little group
of $t_i$, which rotates the $\bblambda_{i,\ah}$, becomes the 
little group of $q_i$, and $\ah$ is the little-group index of the flat-space amplitude.
With these spinors the flat bracket at the bulk point is
\begin{align}\label{eq:flatbracket}
        [i_\ah|q_k|j_\bh]=\tilde\lambda_{i,A\ah}\,q_k^{AB}\,\tilde\lambda_{j,B\bh}
        =\frac{ [\bbi_{\ah}|q_i\tilde q_kq_j|\bbj_{\bh}]}{ \sqrt{ \kappa_i \kappa_j}}\,.
\end{align}
The flat bracket is therefore the matrix $q_i\tilde q_kq_j$ between the AdS spinors, 
up to a factor $1/\sqrt{\kappa_i}$ for each leg.

We now evaluate the chain $\Z_{i;kl;j}=\Z_{ik}\Zt_{kl}\Z_{lj}$ at the saddle point. 
Each separation is $\Z_{ij}^{\bullet}=q_i/\alpha_i-q_j/\alpha_j$.
 Expanding the chain and eliminating $q_l$ and
$\tilde q_l$ using momentum conservation and the relations $q_i\tilde q_i=0$, $q_i\tilde q_j+q_j\tilde q_i=\Ms^\bullet_{ij}\,\one$, 
we find
\begin{align}\label{eq:bulk_chain}
	\Z_{i;kl;j}^\bullet=-\frac{\sum_m\alpha_m}{\prod_m\alpha_m}\,q_i\tilde q_kq_j-\frac{\Ms^\bullet_{ik}}{\alpha_k\alpha_l}\,\Z_{ij}^\bullet\,.
\end{align}
The first term is a flat chain; the second has no flat counterpart, and cancels in the balanced combination:
\begin{align}\label{eq:bulk_diff}
	-\frac{\Ms^\bullet_{il}\Z^\bullet_{i;kl;j}-\Ms^\bullet_{ik}\Z^\bullet_{i;lk;j}}{\Ms^\bullet_{kl}}
	=-\frac{\sum_m\alpha_m}{\prod_m\alpha_m}\,q_i\tilde q_kq_j\,.
\end{align}
Here we used $q_i\tilde q_lq_j=-q_i\tilde q_kq_j$ 
and $\Ms^\bullet_{ik}+\Ms^\bullet_{il}=-\Ms^\bullet_{kl}$. 
Crucially, by \eqref{eq:flatbracket},
\begin{equation}\label{eq:bulk_bracket}
\cL\big[\,[i|q_k|j]\,\big]\Big|_{a^{\bullet}}
=-\frac{\sum_m\alpha_m}{\prod_m\alpha_m}\,\sqrt{\kappa_i\kappa_j}\;[i|q_k|j]\,.
\end{equation}
This is the flat-space limit argument announced in section~\ref{sec:map}.
Note that the balanced combination is the unique one with this property. Indeed, consider 
$f_1\,[\bbi|\Z_{i;kl;j}|\bbj]+f_2\,[\bbi|\Z_{i;lk;j}|\bbj]$, with $f_1$, $f_2$ functions of the Mandelstam operators.
Evaluating this combination at the saddle  point and requiring it to be 
proportional to $[i|q_k|j]$  implies that $f_1\,\Ms^\bullet_{ik}+f_2\,\Ms^\bullet_{il}=0$. 
Thus, up to a normalisation, the balanced bracket is the unique solution. 

\paragraph{Flat-space limit.}
In the large-$p_i$ limit, an operator $\hat s_{ij}^{-1}$ becomes
$\prod_m\alpha_m/\Ms^\bullet_{ij}$, and each bracket is replaced by \eqref{eq:bulk_bracket}.
Using this, we find that the  large-$p_i$ limit of the correlator of four tensors gives $\cA_{4,0}$, and that of two tensors and two gravitons reproduces the flat-space amplitude $\cA_{2,2}$ in \eqref{eq:amps}, 
up to one factor for each graviton leg that we discuss below.
For four gravitons, the $\hat P_c$ in \eqref{eq:wwww_M}, evaluated at the saddle point, 
become proportional to the flat-space products $P_c$ in \eqref{eq:Pc}. 
These satisfy the Pfaffian identity $sP_s+tP_t+uP_u=0$, whose AdS counterpart does not hold away from the bulk point.  As a result, the terms proportional 
to $\mu_1$ and $\mu_2$ in \eqref{eq:wwww_M} drop out in the large-$p_i$ limit.
Thus the limit reproduces the flat-space amplitude $\cA_{0,4}$ in \eqref{eq:amps},
but $\mu_1$ and $\mu_2$ can only be fixed by the CFT.

Finally, let us discuss the overall factor. We already mentioned that 
an amplitude with $n-1$ brackets has coefficients of degree $-n$ in the Mandelstam
variables. The large-$p_i$ limit therefore gives the flat-space amplitude 
times a factor $-\kappa_i\sum_m\alpha_m$ for each graviton leg and an overall $\prod_m\alpha_m$, common to all correlators. The factor per leg is 
fixed by the saddle-point equation for $a_i$, which gives
$\kappa_i\sum_m\alpha_m=-i\,p_i$, with $p_i$ the charge of the operator. 
So each graviton leg comes with a factor $i\,p_i$. This is precisely what 
the two-point functions require: at large $p$, those of $\sigma_p$ and
$v^\pm_p$ are $p^2$ times that of $s^i_p$ (Supplemental Material~\ref{app:boot}), 
so for unit-normalised operators the factors $p_i$ cancel. 
All three correlators then reduce to the flat-space 
amplitudes with the same coefficient, up to phases.

\vspace{-.3cm}
\section{Conclusions}\label{sec:concl}
\vspace{-.1cm}

In this letter we obtained all tree-level four-point correlators of half-BPS operators on AdS$_3\times$S$^3$, including the spinning ones, by introducing a lift from six-dimensional 
flat-space amplitudes. The key novelty of our 
construction is an AdS/CFT analogue of six-dimensional spinor-helicity variables, 
in which R-symmetry spinors play the role of helicity spinors, brackets become 
chains of six-dimensional separation matrices, and Mandelstam variables are 
promoted to differential operators. The correlators 
of four tensors, and of two tensors and two gravitons, 
are obtained as direct lifts of the corresponding flat-space amplitudes of $(2,0)$ supergravity.
Our construction predicts, from a single generating function, the correlators
\begin{equation}\label{new2sigmas}
\bH_{\bm{s}\bm{s}\bm{\sigma}\bm{\sigma}}\,,\quad\;
\bH_{\bm{s}\bm{s}\bm{\sigma}\bm{v}^{+}}\,,\quad\;
\bH_{\bm{s}\bm{s}\bm{v}^{+}\bm{v}^{+}}\,,\quad\;
\bH_{\bm{s}\bm{s}\bm{v}^{+}\bm{v}^{-}}\,,
\end{equation}
and all the others obtained from these by crossing and by conjugation, which exchanges $\bm{v}^+$ and $\bm{v}^-$. 
Of these, only $\bH_{\bm{s}\bm{s}\bm{\sigma}\bm{\sigma}}$ was explicitly known. 
The lift of the four-graviton amplitude yields a two-parameter family of generating 
functions with the flat-space limit built in. 
We fix the parameters, $\mu_1$ and $\mu_2$, by imposing OPE consistency. 
This gives a unique generating function that reproduces the known results for $\bH_{\bm{\sigma}\bm{\sigma}\bm{\sigma}\bm{\sigma}}$ 
and passes further consistency checks. It predicts the new correlators
\begin{equation}\label{new4sigmas}
\begin{alignedat}{4}
&\bH_{\bm{\sigma}\bm{\sigma}\bm{\sigma}\bm{v}^{+}}\,,\;\;
&&\bH_{\bm{\sigma}\bm{\sigma}\bm{v}^{+}\bm{v}^{+}}\,,\;\;
&&\bH_{\bm{\sigma}\bm{\sigma}\bm{v}^{+}\bm{v}^{-}}\,,\;\;
&&\bH_{\bm{\sigma}\bm{v}^{+}\bm{v}^{+}\bm{v}^{+}}\,,\\
&\bH_{\bm{\sigma}\bm{v}^{+}\bm{v}^{+}\bm{v}^{-}}\,,\;\;
&&\bH_{\bm{v}^{+}\bm{v}^{+}\bm{v}^{+}\bm{v}^{+}}\,,\;\;
&&\bH_{\bm{v}^{+}\bm{v}^{+}\bm{v}^{+}\bm{v}^{-}}\,,\;\;
&&\bH_{\bm{v}^{+}\bm{v}^{+}\bm{v}^{-}\bm{v}^{-}}\,,
\end{alignedat}
\end{equation}
and, as before, all the others obtained by crossing and conjugation.

From the AdS point of view one may ask whether the 
values of $\mu_1$ and $\mu_2$ have a bulk interpretation. 
As we saw in section~\ref{sec:traceless}, they are singled out 
by a simple property: the tensor $M_{IJKL}$ is traceless.
This property is purely algebraic and makes no reference to the OPE, so it is tempting to think that it follows from a basic principle. 
In this regard, we recall that in flat space the freedom of changing the trace has a 
familiar interpretation. The four-graviton amplitude admits 
the double-copy representation \cite{Bern:2008qj,Bern:2010ue}
$\cA_{0,4}=-\sum_cn_c(\ah)\,n_c(\bh)/c$, with $n_c=c\,P_c/(stu)$. 
These numerators $n_c$ are those of the four-gluon amplitude of six-dimensional 
$(1,0)$ SYM \cite{Johansson:2017bfl}, and their Jacobi identity $n_s+n_t+n_u=0$ 
is the relation $sP_s+tP_t+uP_u=0$.  
In this language, the terms with $\mu_1$ and $\mu_2$ are a generalised gauge 
transformation of the $n_c$, which drops out in flat space. The AdS correlator, 
instead, is sensitive to it, and selects the gauge for which $M_{IJKL}$ is traceless. 
It would be interesting to explore these observations further. 

Another natural direction is type IIB string theory on T$^4$, rather than on K3.
Our formalism can be extended to include external fermionic chiral primary operators, 
so it can be used to obtain all tree-level four-point correlators of that theory as well. 
We will report on this in \cite{AprileSantagata:inprogress}.
We also expect that higher-derivative corrections can be included 
in our approach by generalising \cite{Chester:2024wnb}. 
This would make direct contact with the stringy amplitudes discussed in \cite{Lin:2015dsa}. 
For the theory on T$^4$, it would also be interesting to 
compare with the recent results from integrability \cite{Cavaglia:2026scj,Cavaglia:2026tqc}.

We conclude with a more immediate application to the spectrum of long double-particle operators. The flavoured double-particle operators mix only among 
themselves \cite{Aprile:2021mvq}. In the flavour-singlet sector, instead, 
they also mix with double-particle operators constructed from the graviton 
multiplet. Using our correlators \eqref{new2sigmas} and \eqref{new4sigmas}, 
the unmixing can now be performed in every sector, and we will report on it elsewhere. This removes the limitation discussed in the introduction on 
the use of unitarity methods to bootstrap quantum-gravity corrections and 
allows the approach of \cite{Aprile:2026yit} to be extended in full.

\section*{Acknowledgments}
\vspace{-.1cm}
FA is supported by RYC2021-031627-I funded by MCIN/AEI/10.13039/501100011033 
and by the program NextGeneration EU/PRTR.  FA also acknowledges support from the
``HeI'' staff exchange program   financed by the MSCA \href{https://cordis.europa.eu/project/id/101182937}{DOI:10.3030/101182937}.
MS would like to thank Nordita (Sweden) and National Taiwan University 
(Taiwan) for their kind hospitality while part of this work was being carried out.
The research of MS is funded by the European Union under 
ERC Synergy Grant MaScAmp 101167287. 
The work of AT was supported by a Royal Society Research Fellows Enhanced Research Expenses grant.
Views and opinions expressed in this letter are
those of the author(s) only and do not necessarily reflect those 
of the European Union or the European Research Council. Neither the
European Union nor the granting authority can be held responsible for them.
\emph{Statement on the use of AI.}  The ideas, arguments and writing of this paper are due to the authors. Claude Opus 5.5 was used to improve our code, to assist with aspects of the analysis, and to perform consistency checks. The authors take full responsibility for all results in this paper.

\providecommand{\href}[2]{#2}\begingroup\raggedright\endgroup

\makeatletter\global\let\auto@bib\@empty\makeatother

\onecolumngrid

\newpage

\appendix

\begin{center}
\textbf{\large Supplemental Material}
\end{center}

\setcounter{equation}{0}
\renewcommand{\theequation}{S\arabic{equation}}

\noindent\textbf{Contents}\par\smallskip
{\hypersetup{linkcolor=black}\setlength{\parindent}{0pt}\setlength{\parskip}{2pt}%
\hyperref[app:flat]{A.\ Flat-space amplitudes}\dotfill\pageref{app:flat}\par
\hyperref[app:lift]{B.\ Components and explicit lifts}\dotfill\pageref{app:lift}\par
\hyperref[app:cov]{C.\ Conformal covariance of the chains}\dotfill\pageref{app:cov}\par
\hyperref[app:boot]{D.\ Bootstrapping the four-graviton correlator}\dotfill\pageref{app:boot}\par}
\bigskip

\subsection*{A.\ Flat-space amplitudes}\smlabel{A}{app:flat}

We recall the four-point superamplitudes of $(2,0)$ supergravity \cite{Heydeman:2018dje}. We first write the tensor and graviton
multiplets as on-shell superfields, and then give the three superamplitudes with the supermomentum delta function reinstated; the amplitudes
\eqref{eq:A40} and \eqref{eq:amps} are their coefficients. For four gravitons we show that the amplitude, which is usually written with four-brackets, takes the form
\eqref{eq:amps} once the four-brackets are traded for products of the brackets $[i|q_k|j]$. The same argument gives the relation among the
products $P_c$ of \eqref{eq:Pc} that lies behind the second term of \eqref{eq:wwww_M}.

In addition to the conventions of section~\ref{sec:map} we take $\epsilon^{12}=1$, and for an antisymmetric $M^{AB}$, in particular $M=q_k$,
we write $[i_\ah|M|j_\bh]=\tilde\lambda_{i,A\ah}M^{AB}\tilde\lambda_{j,B\bh}$. The four-bracket is
$[1_{\ah_1}2_{\ah_2}3_{\ah_3}4_{\ah_4}]=\epsilon^{ABCD}\tilde\lambda_{1,A\ah_1}\tilde\lambda_{2,B\ah_2}\tilde\lambda_{3,C\ah_3}\tilde\lambda_{4,D\ah_4}$.
The Mandelstam variables are $s={\rm Pf}(q_1+q_2)$, $t={\rm Pf}(q_1+q_4)$, $u={\rm Pf}(q_1+q_3)$, with $s+t+u=0$. A null momentum also
factorises with spinors of the opposite chirality, $q_i^{AB}=\epsilon^{ab}\lambda^A_{i,a}\lambda^B_{i,b}$, where $a=1,2$ is an index of the other
$SU(2)$ of the little group \cite{Cheung:2009dc}.

\paragraph{Multiplets.} The states of the two multiplets are collected in on-shell superfields, with Grassmann variables $\eta^I_a$, where
$I=1,2$ is an index of an $SU(2)$ subgroup of the R-symmetry $USp(4)$, raised and lowered with $\epsilon$ \cite{Heydeman:2018dje}:
\begin{align}\label{eq:superfields}
\begin{split}
	\Phi^i(\eta)&=\phi^i+\dots+\eta^I_a\eta_{I,b}\,B^{i,ab}+\dots+(\eta)^4\,\bar\phi^i\,,\\
	\Phi_{(\ah\bh)}(\eta)&=B_{\ah\bh}+\dots+\eta^I_a\eta_{I,b}\,G^{ab}{}_{\ah\bh}+\dots+(\eta)^4\,\bar B_{\ah\bh}\,.
\end{split}
\end{align}
Expanding in the four $\eta^I_a$, the tensor multiplet contains five scalars, $\phi^i$, $\bar\phi^i$ and the three terms of order $\eta^2$ that
are antisymmetric in $ab$ and symmetric in $IJ$, a chiral 2-form $B^{i,ab}$ in the $(\mathbf3,\mathbf1)$ of the little group
$SU(2)\times SU(2)$, and four fermions in the $(\mathbf2,\mathbf1)$. The graviton multiplet carries the symmetric pair $(\ah\bh)$ of the second
$SU(2)$ on all its components: it contains the graviton $G^{ab}{}_{\ah\bh}$ in the $(\mathbf3,\mathbf3)$, five 2-forms in the
$(\mathbf1,\mathbf3)$, namely $B_{\ah\bh}$, $\bar B_{\ah\bh}$ and three of order $\eta^2$, with the duality opposite to that of $B^{i,ab}$, and
four gravitini in the $(\mathbf2,\mathbf3)$. The lowest components are the scalar $\phi^i$ and the 2-form $B_{\ah\bh}$, whose field strength is a
chiral 3-form, on shell the symmetric bispinor $\tilde\lambda_{A(\ah}\tilde\lambda_{B\bh)}$. This is the polarisation that a leg of the graviton
multiplet carries in section~\ref{sec:map}.

Supersymmetry requires every four-point superamplitude to be proportional to
$\delta^8(Q)=\delta^8\big(\sum_i\lambda^A_{i,a}\eta^{Ia}_i\big)$, of degree eight in the $\eta$'s, and the coefficient is the amplitude $\cA_{n,m}$ of \eqref{eq:A40} and \eqref{eq:amps}; we denote the superamplitude by $\cA^{(2,0)}_{n,m}$. All the dependence on the $\eta$'s and on the index $a$ sits in $\delta^8(Q)$, while $\cA_{n,m}$ depends
only on the momenta and on the $\tilde\lambda_{i,\ah}$, and carries the labels of the superfields: a flavour index for each tensor and a pair
$(\ah\bh)$ for each graviton. Component amplitudes follow by extracting powers of the $\eta$'s. Up to conventions for the Mandelstam variables
and the normalisation of the states, the superamplitudes below are those of \cite{Heydeman:2018dje}.

\paragraph{Four tensors.} The superamplitude is
\begin{align}\label{eq:A40super}
	\cA^{(2,0)}_{4,0}=-\delta^8(Q)\,\bigg(\frac{\delta^{i_1i_2}\delta^{i_3i_4}}{s}+\frac{\delta^{i_1i_4}\delta^{i_2i_3}}{t}
	+\frac{\delta^{i_1i_3}\delta^{i_2i_4}}{u}\bigg)\,.
\end{align}
Each term is the exchange of the graviton multiplet between two pairs of tensors of equal flavour, in the channel of its pole, and there are no
contact terms.

\paragraph{Two tensors and two gravitons.} The superamplitude is
\begin{align}\label{eq:A22super}
	\cA^{(2,0)}_{2,2}=-\delta^{i_1i_2}\,\delta^8(Q)\,\frac{[3_{(\ah_3}|q_1|4_{(\ah_4}]\,[3_{\bh_3)}|q_2|4_{\bh_4)}]}{stu}\,.
\end{align}
The two brackets are equal up to a sign, since $[3|q_3|4]=[3|q_4|4]=0$ and therefore $[3|q_1|4]=-[3|q_2|4]$. In \cite{Heydeman:2018dje} the same
amplitude is written with two four-brackets, with the indices of the two tensors contracted. Since
$\epsilon^{\ah\bh}\tilde\lambda_{i,A\ah}\tilde\lambda_{i,B\bh}=q_{i,AB}$, the contraction trades the spinors of legs 1 and 2 for their momenta, and
\begin{align}\label{eq:fb_contract}
	\epsilon^{\ah_1\bh_1}\epsilon^{\ah_2\bh_2}\,[1_{\ah_1}2_{\ah_2}3_{(\ah_3}4_{(\ah_4}]\,[1_{\bh_1}2_{\bh_2}3_{\bh_3)}4_{\bh_4)}]
	=-2\,[3_{(\ah_3}|q_1|4_{(\ah_4}]\,[3_{\bh_3)}|q_1|4_{\bh_4)}]\,.
\end{align}
With the tensor states normalised as $i\epsilon^{\ah\bh}/\sqrt2$, \eqref{eq:A22super} is therefore, for a single flavour, the component with two
tensors of the four-graviton superamplitude below, taken with a free pair $(\ah_i\bh_i)$ at each leg.

\paragraph{Four gravitons.} The superamplitude is
\begin{align}\label{eq:A04super}
	\cA^{(2,0)}_{0,4}=\delta^8(Q)\,\frac{\fbA\fbB}{stu}=-\frac{\delta^8(Q)}{(stu)^2}\sum_{c=s,t,u}c\,P_c(\ah)\,P_c(\bh)\,,
\end{align}
symmetrised in each pair $(\ah_i\bh_i)$. The first form follows from the formula of \cite{Heydeman:2018dje}, and the second is \eqref{eq:amps}. To relate them,
we use the Pfaffian identity
\begin{align}\label{eq:Xc}
	{\rm Pf}(M)\,[1_{\ah_1}2_{\ah_2}3_{\ah_3}4_{\ah_4}]=[1_{\ah_1}|M|2_{\ah_2}][3_{\ah_3}|M|4_{\ah_4}]
	-[1_{\ah_1}|M|3_{\ah_3}][2_{\ah_2}|M|4_{\ah_4}]+[1_{\ah_1}|M|4_{\ah_4}][2_{\ah_2}|M|3_{\ah_3}]\,,
\end{align}
which holds for an antisymmetric $M$ and every choice of the indices. For $M=q_1+q_2$ the first product vanishes, and similarly for $M=q_1+q_4$
and $M=q_1+q_3$. With the relations \eqref{eq:K}, $[i|q_l|j]=-[i|q_k|j]$ and $[j|q_k|i]=-[i|q_k|j]$, the other two
products are the $P_c$ of \eqref{eq:Pc}, and
\begin{align}\label{eq:XP}
	s\,\fbA=P_t(\ah)-P_u(\ah)\,,\qquad t\,\fbA=P_u(\ah)-P_s(\ah)\,,\qquad u\,\fbA=P_s(\ah)-P_t(\ah)\,.
\end{align}
Eliminating the four-bracket gives one relation among the $P_c$,
\begin{align}\label{eq:P_rel_flat}
	s\,P_s(\ah)+t\,P_t(\ah)+u\,P_u(\ah)=0\,.
\end{align}
The equality of the two forms in \eqref{eq:A04super} holds already for a free pair $(\ah_i\bh_i)$ at each leg, before the symmetrisation. To
see it, write $P_s=P_u-t\,[1234]$ and $P_t=P_u+s\,[1234]$: in $\sum_cc\,P_c(\ah)P_c(\bh)$ the terms with $P_u$ cancel because $s+t+u=0$, and
what is left is $st(s+t)\,\fbA\fbB=-stu\,\fbA\fbB$. Because of \eqref{eq:P_rel_flat}, $\cA_{0,4}$ can be written as
$\sum_{c,c'}M_{cc'}P_c(\ah)P_{c'}(\bh)$ in many ways, related by shifts $M_{cc'}\to M_{cc'}+c\,g_{c'}$ as in \eqref{eq:wwww_M}; our result is one
of them. In flat space all these forms are equal; in AdS their lifts differ. Finally, contracting all four pairs of \eqref{eq:A04super}, taken
with free pairs, with $i\epsilon^{\ah\bh}/\sqrt2$ gives $-\delta^8(Q)(1/s+1/t+1/u)$, the single-flavour \eqref{eq:A40super}: for one flavour
all three superamplitudes are components of the four-graviton one.

\subsection*{B.\ Components and explicit lifts}\smlabel{B}{app:lift}

In section~\ref{sec:corr} we gave the lift of $\cA_{2,2}$ directly in pure-pole form, \eqref{eq:master}, i.e.\ as products of chains times inverse Mandelstam operators acting on $\bPhi$. Here we show how this form follows from the balanced brackets, and we give its components
and those of the four-graviton correlator for the different graviton modes. We also work out the explicit form of one term of the latter. We
write $E_{abc}=\hat s^{-a}\,\hat t^{-b}\,\hat u^{-c}$. In terms of the $\bar D$-functions in the conventions of \cite[App.~D]{Arutyunov:2002fh},
\begin{equation}\label{eq:EDbar}
	E_{abc}\,\bPhi=\frac{(-1)^{a+b+c}}{(\bz_{13}^2\bz_{24}^2)^{a+b+c+1}}\;\bar D_{1+a+c,\,1+a+b,\,1+b+c,\,1}(\bU,\bV)\,,
\end{equation}
with the 6d cross ratios $\bU=\bz_{12}^2\bz_{34}^2/(\bz_{13}^2\bz_{24}^2)$ and $\bV=\bz_{14}^2\bz_{23}^2/(\bz_{13}^2\bz_{24}^2)$.

\paragraph{Two tensors and two gravitons.} Expanding the product of balanced brackets in $\cL[\cA_{2,2}]$, the product of $[3|\Z_{3;12;4}|4]$ with itself has
coefficient $\hat t/(\hat s^3\hat u)$, that of $[3|\Z_{3;21;4}|4]$ with itself has $\hat u/(\hat s^3\hat t)$, and each of the two mixed products has $-1/\hat s^3$.
Reducing to pure poles with \eqref{purepoles}, $\hat t/(\hat s^3\hat u)=-E_{300}-E_{201}$ and $\hat u/(\hat s^3\hat t)=-E_{300}-E_{210}$.
The four terms with $E_{300}$ add up to a single product, because $[3|\Z_{3;12;4}|4]+[3|\Z_{3;21;4}|4]=-\bz_{12}^2\,[3|\Z_{34}|4]$
by \eqref{eq:chainK}. The result is \eqref{eq:master}, which in terms of the $E_{abc}$ reads
\begin{equation}\label{eq:master_poles}
\begin{split}
    \bH_{(\ah_3\bh_3)(\ah_4\bh_4)}^{i_1i_2}
     =-\delta^{i_1i_2}\Big[&\bz_{12}^4\,[3_{(\ah_3}|\Z_{34}|4_{(\ah_4}]\,[3_{\bh_3)}|\Z_{34}|4_{\bh_4)}]\,E_{300}\\
     &+\Big([3_{(\ah_3}|\Z_{3;12;4}|4_{(\ah_4}]\,[3_{\bh_3)}|\Z_{3;12;4}|4_{\bh_4)}]\,E_{201}+(1\leftrightarrow2)\Big)\Big]\bPhi\,.
\end{split}
\end{equation}
The first term has no flat-space counterpart, since $[3|q_1|4]+[3|q_2|4]=0$ by \eqref{eq:K}. The components follow from \eqref{eq:pols}:
$\bH^{i_1i_2}_{\bm{s}\bm{s}\bm{\cO}\bm{\cO}'}=\delta^{i_1i_2}\,\bH_{\bm{s}\bm{s}\bm{\cO}\bm{\cO}'}$ is \eqref{eq:master_poles} with $(\ah\bh)=(11)$, $(12)$, $(22)$ for $\bm{\cO}=\bm{v}^+,\bm{\sigma},\bm{v}^-$,
times $\sqrt2$ for each $\bm{\sigma}$. The chains are polynomials in $z$ and $w$. As a $2\times2$ array, with rows labelled by $\ah$ and columns by $\bh$,
\begin{align}\label{eq:brackets}
	\big([3_{\ah}|\Z_{3;12;4}|4_{\bh}]\big)_{\ah\bh}=\begin{pmatrix}\bar K_u&i\bar Q\\-iQ&K_u\end{pmatrix},
\end{align}
and $[3|\Z_{3;21;4}|4]$ follows by $1\leftrightarrow2$. Here every $w_{ij}$ and $\bar w_{ij}$ carries $\sqrt{a_ia_j}$, and
\begin{align}\label{eq:structs}
	K_t=\bar z_{12}z_{23}z_{14}\bar w_{34}-w_{12}\bar w_{23}\bar w_{14}z_{34}\,,\qquad K_u=-K_t\big|_{1\leftrightarrow2}\,,\qquad
	Q=w_{14}\bar w_{13}z_{23}\bar z_{24}-w_{24}\bar w_{23}z_{13}\bar z_{14}\,.
\end{align}
Inserting \eqref{eq:brackets} into \eqref{eq:master_poles} gives, with $|X|^2=X\bar X$,
\begin{align}\label{eq:ssVV}
\begin{split}
	\bH_{\bm{s}\bm{s}\bm{\sigma}\bm{\sigma}}&=-\Big[|K_t-K_u|^2E_{300}+|K_t|^2E_{210}+|K_u|^2E_{201}+|Q|^2\big(E_{210}+E_{201}\big)\Big]\bPhi\,,\\
	\bH_{\bm{s}\bm{s}\bm{v}^-\bm{v}^-}&=-\Big[(K_t-K_u)^2\,E_{300}+K_t^2\,E_{210}+K_u^2\,E_{201}\Big]\bPhi\,,\\
	\bH_{\bm{s}\bm{s}\bm{v}^-\bm{v}^+}&=Q^2\,\big(E_{210}+E_{201}\big)\,\bPhi\,,\\
	\bH_{\bm{s}\bm{s}\bm{\sigma}\bm{v}^-}&=-i\sqrt2\,\bar Q\,\big(K_t\,E_{210}+K_u\,E_{201}\big)\,\bPhi\,,
\end{split}
\end{align}
and the other components follow by $z\leftrightarrow\bar z$, $w\leftrightarrow\bar w$, which exchanges $v^+$ and $v^-$, and by $3\leftrightarrow4$.

\paragraph{Four gravitons.} The components of \eqref{eq:wwww_M} follow from
\eqref{eq:pols} in the same way, now with a polarisation pair at every point. For four $v^+$ all indices are 1, and only the products
$\hat P_c(1)$ with $\ah_i=1$ at every point enter,
\begin{align}\label{eq:v4comp}
	\bH_{\bm{v}^+\bm{v}^+\bm{v}^+\bm{v}^+}=\sum_{c,c'=s,t,u}M_{cc'}(\hat s,\hat t,\hat u)\,\hat P_c(1)\,\hat P_{c'}(1)\,\bPhi\,,
\end{align}
while for four $\sigma$'s every point carries one index 1 and one index 2,
\begin{align}\label{eq:s4comp}
	\bH_{\bm{\sigma}\bm{\sigma}\bm{\sigma}\bm{\sigma}}=\frac14\sum_{\ah}\,\sum_{c,c'=s,t,u}M_{cc'}(\hat s,\hat t,\hat u)\,\hat P_c(\ah)\,\hat P_{c'}(\bar a)\,\bPhi\,,
\end{align}
where $\ah$ runs over the 16 choices of the four indices, $\bar a_i=3-\ah_i$ is the complementary choice, and $\frac14=(1/\sqrt2)^4$ comes from
\eqref{eq:pols}. Taking the coefficients of $\prod_ia_i^{p_i-1}$ as in \eqref{eq:gen_long}, \eqref{eq:s4comp} reproduces the correlators of four
$\sigma_p$ of \cite{Behan:2024srh} and \cite[(30)--(36)]{Aprile:2025kfk} at all KK levels, although none of them was used to fix
$\mu_1$ and $\mu_2$. The components with vectors, such as \eqref{eq:v4comp}, are new. Note that the components with
$v^\pm_1$, the R-symmetry currents, vanish, as they should: a graviton polarisation contains two of the spinors \eqref{eq:shv}, so every term
with a graviton at point $i$ carries at least one factor $a_i$, and there is no coefficient of $a_i^0$. The graviton generating functions
\eqref{eq:genops} accordingly start at $p=2$.

\paragraph{One term of the four-graviton lift.} For four gravitons the explicit form of the lift is long, so we work it out
for a single term of \eqref{eq:wwww_M}, $M_{ss}P_s(\ah)P_s(\bh)$, with both products along the $s$-channel pairing, to show how the Mandelstam
operators in the $\hat P_c$ combine with the coefficients $M_{cc'}$ into the pure poles $E_{abc}$. With \eqref{eq:hat},
\begin{align}\label{eq:Ps_W}
	\hat P_s(\ah)=\frac{1}{\hat s^2}\,[1|\hat t\,\Z_{1;34;2}-\hat u\,\Z_{1;43;2}|2]\,[3|\hat t\,\Z_{3;12;4}-\hat u\,\Z_{3;21;4}|4]
	=\frac1{\hat s^2}\sum_{a=0}^2(-1)^a\,\hat t^{2-a}\hat u^a\,W_{s,a}(\ah)\,,
\end{align}
with the index $\ah_i$ on the spinor of leg $i$ and
\begin{align}\label{eq:Wsa}
\begin{split}
	&W_{s,0}=[1|\Z_{1;34;2}|2]\,[3|\Z_{3;12;4}|4]\,,\qquad W_{s,2}=[1|\Z_{1;43;2}|2]\,[3|\Z_{3;21;4}|4]\,,\\
	&W_{s,1}=[1|\Z_{1;43;2}|2]\,[3|\Z_{3;12;4}|4]+[1|\Z_{1;34;2}|2]\,[3|\Z_{3;21;4}|4]\,.
\end{split}
\end{align}
The coefficient of $W_{s,a}(\ah)W_{s,b}(\bh)$ is $(-1)^AM_{ss}(\hat s,\hat t,\hat u)\,\hat t^{4-A}\hat u^A/\hat s^4$ with $A=a+b$. Reducing it
to pure poles with \eqref{purepoles} gives
\begin{align}\label{eq:lift_PsPs}
	M_{ss}(\hat s,\hat t,\hat u)\,\hat P_s(\ah)\,\hat P_s(\bh)\,\bPhi=\sum_{a,b=0}^2W_{s,a}(\ah)\,W_{s,b}(\bh)\,E^{ss}_{a+b}\,\bPhi\,,
\end{align}
with
\begin{align}\label{eq:Dss}
	E^{ss}_0=-\tfrac1{10}\big(E_{203}+4E_{302}+6E_{401}+3E_{500}\big)\,,\quad
	E^{ss}_1=-\tfrac1{10}\big(E_{302}+3E_{401}+3E_{500}\big)\,,\quad
	E^{ss}_2=\tfrac1{10}\big(E_{311}-3E_{500}\big)\,,
\end{align}
and $E^{ss}_3$, $E^{ss}_4$ from $E^{ss}_1$, $E^{ss}_0$ by $\hat t\leftrightarrow\hat u$, i.e.\ $E_{abc}\to E_{acb}$. The other terms of
\eqref{eq:wwww_M} are lifted in the same way; the result is a sum of products of chains times $E_{abc}\,\bPhi$ with $a+b+c=5$, as
\eqref{eq:master_poles} is, with $a+b+c=3$.

\subsection*{C.\ Conformal covariance of the chains}\smlabel{C}{app:cov}

In section~\ref{sec:map} we built the polarisation structures from chains, because a chain transforms under the conformal group of the boundary
with definite 2d weights, set by its end points and by the points it visits. In section~\ref{sec:corr} we used that the contraction
of four spinors with $\epsilon_{ABCD}$ is not covariant, which is why the lift does not respect the Pfaffian identity. Here we derive both statements, first for the conformal transformations of the 2d positions and
then for the R-symmetry, under which the graviton modes acquire weights equal to their 2d spins, as half-BPS operators must.
At the end we show why a single chain is not the right lift of a bracket.

A general chain is
\begin{align}\label{eq:chain}
	[\bbi_{\ah_i}|\Z_{ik_1}\Zt_{k_1k_2}\Z_{k_2k_3}\cdots\Zt_{k_{2n-1}k_{2n}}\Z_{k_{2n}j}|\bbj_{\ah_j}]\,,
\end{align}
a product of $2n+1$ separation matrices along a path that starts and ends at the points of the two spinors. It alternates $\Z$ and $\Zt$, with $\Z$
at both ends, because both spinors carry an upper index. At four points every chain with $n\ge2$ reduces to chains with $n\le1$, with coefficients
polynomial in the $\bz^2$'s. Translations, Lorentz rotations and dilatations act simply on the chains \eqref{eq:chain}, and a special conformal transformation is $J$, followed by a translation and by $J$ again, where $J$ is the 6d inversion followed by a reflection, which keeps the chirality. It acts as $z_i\to-1/z_i$,
$\bar z_i\to-1/\bar z_i$, $\sqrt{a_i}\,\omega_i\to\sqrt{a_i}\,\omega_i/|z_i|$ and $\sqrt{a_i}\,\bar\omega_i\to\sqrt{a_i}\,\bar\omega_i/|z_i|$, i.e.\
$t_i\to t_i/|z_i|^2$ with fixed direction. Let $x$ stand for all the variables $(z_i,\bar z_i,a_i,w_i,\bar w_i)$ and $x'=Jx$. A structure $f$ is
covariant with weights $(h_i,\hb_i)$ if
\begin{align}\label{eq:cov_law}
	f(x')=\Omega(x)\,f(x)\,,\qquad \Omega(x)=\prod_i z_i^{2h_i}\,\bar z_i^{2\hb_i}\,.
\end{align}
For instance $\bz_{12}^2(x')=\bz_{12}^2(x)/(|z_1|^2|z_2|^2)$, so $1/(\bz_{12}^2)^\Delta$ has $(h_i,\hb_i)=(\frac\Delta2,\frac\Delta2)$ at the points 1
and 2. The spinors \eqref{eq:shv} depend only on $\sqrt{a_i}\,\omega_i$ and $\sqrt{a_i}\,\bar\omega_i$, so
\begin{align}\label{eq:cov_J}
	\bblambda_{i,\ah}(x')=\bblambda_{i,\ah}(x)/|z_i|\,,
\end{align}
without a matrix. With $\E={\rm diag}(\epsilon,\epsilon)$ and $\Z_i^{-1}=\Zt_i/|z_i|^2$ one finds $\Z_i(x')=\E^{\rm T}\Z_i^{-1}\E$, hence
\begin{align}
	\Z_{ij}(x')=-\,\E^{\rm T}\Z_i^{-1}\Z_{ij}\Z_j^{-1}\E\,,\qquad
	\Zt_{ij}(x')=-\frac{\E^{\rm T}\Z_i\Zt_{ij}\Z_j\E}{|z_i|^2|z_j|^2}\,.
\end{align}
On the spinors only the diagonal blocks of $\Z_i$ act, since its off-diagonal block $T_i=i\epsilon\,t_i\,\epsilon^{\rm T}$, \eqref{eq:Zmat}, obeys
$T_i^{\rm T}\omega_i=T_i\bar\omega_i=0$: $\Z_i\bblambda_{i,1}=\bar z_i\,\E\bblambda_{i,1}$ and
$\Z_i\bblambda_{i,2}=z_i\,\E\bblambda_{i,2}$. So the spinors are eigenvectors of the local rotation $R_i=|z_i|\,\Z_i^{-1}\E$, with eigenvalues
$z_i/|z_i|$ and $\bar z_i/|z_i|$. In a chain the factors at the intermediate points cancel, $\Z_k^{-1}\Z_k=\one$, and
\begin{align}\label{eq:chain_J}
	[\bbi_1|\Z_{ik_1}\Zt_{k_1k_2}\Z_{k_2j}|\bbj_1](x')=\frac{[\bbi_1|\Z_{ik_1}\Zt_{k_1k_2}\Z_{k_2j}|\bbj_1](x)}{|z_i|\,\bar z_i\;|z_{k_1}|^2|z_{k_2}|^2\;|z_j|\,\bar z_j}\,,
\end{align}
with $\bar z_i$ ($\bar z_j$) replaced by $z_i$ ($z_j$) for $\ah_i=2$ ($\ah_j=2$); longer chains work the same way. This is \eqref{eq:cov_law} with
$(h,\hb)=(-\frac14,-\frac34)$ at an end with $\ah_i=1$, $(-\frac34,-\frac14)$ at an end with $\ah_i=2$, and $(-\frac12,-\frac12)$ at an intermediate
point. The two spinors of a graviton sit at the ends of two different brackets, so the pairs $(11)$, $(12)$, $(22)$ have
$h-\hb=1,0,-1$, the spins of $v^+$, $\sigma$, $v^-$, while $h+\hb$ comes from $a_i$ and the scalar factors. At an end, $1/(|z_i|\bar z_i)$ combines the 6d weight $\frac12$, the factor $\sqrt{a_i}$ of the spinor and the eigenvalue of $R_i$, which is
the rotation of the spinor. The contraction $\epsilon_{ABCD}\bblambda^A_1\bblambda^B_2\bblambda^C_3\bblambda^D_4$, by contrast, is only rescaled by
\eqref{eq:cov_J} and has no such phases, so it is not covariant.

The S$^3$ inversion $w_i\to-1/w_i$, $\bar w_i\to-1/\bar w_i$, $a_i\to a_i|w_i|^2$ at fixed $z_i$ is an $SO(4)\subset SO(5,1)$ rotation:
$\Z_i\to\E\Z_i\E^{\rm T}$, the $\bz^2$'s are invariant, and $\bblambda_{i,1}\to(\bar w_i/|w_i|)\,\E\bblambda_{i,1}$,
$\bblambda_{i,2}\to(w_i/|w_i|)\,\E\bblambda_{i,2}$. The $\E$'s cancel in a chain, which then obeys $f(x')=\prod_iw_i^{-2j_i}\bar w_i^{-2\jb_i}f(x)$
with $(j,\jb)=(\frac14,-\frac14)$ at an end with $\ah_i=1$, $(-\frac14,\frac14)$ at an end with $\ah_i=2$, and $(0,0)$ at an intermediate point. The
pairs $(11)$, $(12)$, $(22)$ then have $j-\jb=1,0,-1$, equal to $h-\hb$, as required for the half-BPS $v^+$, $\sigma$, $v^-$.

\paragraph{The naive lift of the bracket.} Covariance alone does not select the lift of a bracket. The single chain $[\bbi|\Z_{i;kl;j}|\bbj]$ has the same weights as the balanced bracket
\eqref{eq:hat}, so one may ask whether the simpler choice $\cL\big[\,[i|q_k|j]\,\big]=[\bbi|\Z_{i;kl;j}|\bbj]$ would work. It does not. Since
$\Z_{i;kl;j}+\Z_{i;lk;j}=-\bz_{kl}^2\,\Z_{ij}$, it violates the first relation in \eqref{eq:K}, and the result depends on how the amplitude is
written: for $\cA_{2,2}$, using $[3|q_1|4]$ twice, $[3|q_2|4]$ twice, or one of each gives three different correlators. They differ from
\eqref{eq:master} by terms proportional to $[3|\Z_{34}|4]$. By \eqref{eq:bulk_chain} these terms survive in the flat-space limit, so none of the
three reduces to $\cA_{2,2}$, and none reproduces the known $\bH_{\bm{s}\bm{s}\bm{\sigma}\bm{\sigma}}$.

\subsection*{D.\ Bootstrapping the four-graviton correlator}\smlabel{D}{app:boot}

Here we first show how superconformal symmetry and the spectrum fix the two constants in \eqref{eq:g_family}. We then drop the
ansatz \eqref{eq:wwww_M} and consider a general covariant four-graviton correlator $\bH_{(\ah_i\bh_i)}$. We show that the conditions of the bootstrap of \cite{Behan:2024srh}, together with
$\langle\sigma\sigma\sigma\sigma\rangle$, fix it. The result is again \eqref{eq:wwww_M}, with the same $\mu_1$ and $\mu_2$, and it satisfies the same conditions at higher charges, which were not used to fix it. Throughout, the two-point functions are normalised as
\begin{align}\label{eq:2pt}
\begin{split}
	\langle s^i_ps^j_p\rangle&=\frac{\delta^{ij}}{p}\,\frac{|w_{12}|^{2p}}{|z_{12}|^{2p}}\,,\qquad
	\langle \sigma_p\sigma_p\rangle=\frac{p^2-1}{p}\,\frac{|w_{12}|^{2p}}{|z_{12}|^{2p}}\,,\\
	\langle v^+_pv^+_p\rangle&=p\,\frac{|w_{12}|^{2p-2}}{|z_{12}|^{2p-2}}\frac{w_{12}^2}{z_{12}^2}\,,\quad
	\langle v^-_pv^-_p\rangle=p\,\frac{|w_{12}|^{2p-2}}{|z_{12}|^{2p-2}}\frac{\bar w_{12}^2}{\bar z_{12}^2}\,.
\end{split}
\end{align}
For $s^i_p$ and $\sigma_p$ this is the normalisation of \cite{Aprile:2025kfk}. Given the normalisation of the $\sigma_p$, that of the
$v^\pm_p$ is not a free choice: under the hidden symmetry the $v^\pm_p$ and the $\sigma_p$ are rotated into each other, \eqref{eq:pols}, so the two are
tied. We derive it below from
the R-symmetry Ward identity.

We work in position space. The 2d cross ratios are $U=x\xb$ and $V=(1-x)(1-\xb)$, with $x=z_{12}z_{34}/(z_{13}z_{24})$, and the 6d ones are
$\bU$ and $\bV$ of \eqref{eq:EDbar}. In terms of the box function
$\Phi=\bar D_{1111}$, \eqref{eq:Phi} is $\bPhi=\Phi(\bU,\bV)/(\bz_{13}^2\bz_{24}^2)$, and at fixed charges the correlators contain derivatives of
$\Phi(U,V)$. We split the reduced correlator, for each R-symmetry monomial, into its parts even and odd under
$x\leftrightarrow\xb$, and write each as $c_\Phi\Phi+c_U\log U+c_V\log V+{}$(rational), with rational coefficients. In the $s$-channel, $U\to0$ at fixed $V$, the
single-particle poles appear in $c_V$, at powers of $U$ below the double-trace threshold. There the $\log V$ part of the correlator must be a sum, over the single-particle multiplets allowed by the $SU(2)_L\times SU(2)_R$ selection rules, of the superblocks of \cite{Aprile:2021mvq}, which factorise into left and right $PSU(1,1|2)$ blocks and so apply to the $v$'s with their left and right weights. Consider
$\langle\sigma\sigma v^-v^-\rangle$ at $p_i=(2,2,3,3)$, where $\sigma_2$, $v^\pm_1$ and $v^\pm_3$ can be exchanged. With $g_c$ as in
\eqref{eq:g_family} and the coefficients of the five superblocks left free, the powers $U^{-1}$, $U^0$ and $U^1$ give an overdetermined linear system. Its unique solution is $(\mu_1,\mu_2)=(\frac7{10},\frac1{10})$, with coefficients $\frac{160}3$, $-18$ and $\frac23$ for $\sigma_2$, $v^+_1$ and $v^+_3$, while
$v^-_1$ and $v^-_3$ do not contribute at these orders. The same conditions at $(3,3,3,3)$ and at $(3,3,4,4)$, each taken alone, give the same
$\mu_1$ and $\mu_2$. If the pole bound \eqref{eq:polebound} is relaxed by one order, $g_c$ can contain a third term, $\mu_3\,c^6/(stu)^4$; it produces
a pole at $U^{-1}$, below the lowest exchange, and this sets $\mu_3=0$.

A general covariant $\bH_{(\ah_i\bh_i)}$ is a sum of products of four chains \eqref{eq:chainK} in which each point appears twice, once with
$\ah_i$ and once with $\bh_i$, symmetrised in each pair. There are 75 such products, and over functions of $(\bU,\bV)$ 52 of them are
independent, which is the number of $SO(4)$ invariants in $[(2,2)+(3,1)+(1,3)]^{\otimes4}$; Bose symmetry leaves 28 functions. On configurations with
fixed $(\bU,\bV)$ and generic $a_i$ the 52 functions are constants, and whether a component fixes them is a rank test. The projections of the 52
structures have rank 52 on $v^\pm v^\pm v^\pm v^\pm$, but only 45 on $\sigma\sigma\sigma\sigma$, i.e.\ 24 of the 28 Bose-symmetric functions. The
$\sigma\sigma\sigma\sigma$ correlators of \cite{Aprile:2025kfk} lie in the span of the 45 and fix the 45 visible functions; the remaining 7
directions (4 with Bose symmetry) are arbitrary functions $h_j(\bU,\bV)$, which only correlators with vectors can see.

To fix them we use the bootstrap conditions in position space, with the same split as above. The first are singularity rules: in the $s$-channel $c_\Phi$ and $c_U$ vanish below the double-trace threshold, and
$c_V$, which carries the single-particle poles, contains only the powers of $U$ at which exchanges allowed by the $SU(2)_L\times SU(2)_R$ selection
rules sit; likewise in the $t$- and $u$-channels. The second is factorisation through the cubic couplings \cite{Arutyunov:2000by}.
For unit-normalised operators the known ones, with at most one vector, are \cite[(3.40)]{Behan:2024srh}
\begin{align}\label{eq:cubic}
\begin{split}
	&C^{ss\sigma}_{k_1k_2k_3}=\frac{1}{\sqrt N}\sqrt{\frac{2k_1k_2k_3}{k_3^2-1}}\,,\qquad
	C^{ssv}_{k_1k_2k_3}=\frac{i}{\sqrt N}\sqrt{\frac{k_1k_2}{k_3}}\,,\\
	&C^{\sigma\sigma\sigma}_{k_1k_2k_3}=\frac{k_1^2+k_2^2+k_3^2-2}{\sqrt N}\sqrt{\frac{k_1k_2k_3}{2(k_1^2-1)(k_2^2-1)(k_3^2-1)}}\,,\qquad
	C^{\sigma\sigma v}_{k_1k_2k_3}=i\,\frac{k_1^2+k_2^2-k_3^2-1}{2\sqrt N}\sqrt{\frac{k_1k_2}{(k_1^2-1)(k_2^2-1)k_3}}\,,
\end{split}
\end{align}
with $k_3$ the charge of the third operator and $v=v^\pm_{k_3}$; the couplings of $s^is^j$ carry $\delta^{ij}$, and the factors of $i$ go with
the normalisation of the vector blocks in \cite{Behan:2024srh}. Since $s_p$ and $\sigma_p$ have the same quantum numbers, replacing a pair
$s_{k_1}s_{k_2}$ by $\sigma_{k_1}\sigma_{k_2}$ multiplies each single-particle exchange $X$ in that channel by $C^{\sigma\sigma X}/C^{ssX}$,
whatever the operators at the other two points. With the normalisations $N_\cO$ of the two-point functions \eqref{eq:2pt}, the factor
becomes, by \eqref{eq:cubic},
\begin{align}\label{eq:ratio_rule}
\begin{split}
	r_X=\sqrt{\frac{N_{\sigma_{k_1}}N_{\sigma_{k_2}}}{N_{s_{k_1}}N_{s_{k_2}}}}\;\frac{C^{\sigma\sigma X}_{k_1k_2k}}{C^{ssX}_{k_1k_2k}}
	&=\tfrac12\big(k_1^2+k_2^2-k^2-1\big)\qquad(X=v^\pm_k)\,,\\
	&=\tfrac12\big(k_1^2+k_2^2+k^2-2\big)\qquad(X=\sigma_k)\,.
\end{split}
\end{align}
We decomposed the $\log V$ part of $\bH_{\bm{s}\bm{s}\bm{v}^-\bm{v}^-}$, \eqref{eq:ssVV}, at the $s$-channel poles below threshold into the same superblocks. The condition is that the $\log V$ part of $\langle\sigma\sigma v^-v^-\rangle$ is the same sum with each coefficient multiplied by $r_X$. The
pair $v^-v^-$ is the same on both sides, so neither the unknown couplings with two vectors nor the normalisation of the $v$'s enters.

The same decomposition fixes the normalisation of the $v^\pm_p$. 
The multiplet $v^+_1$ is that of the $SU(2)_L$ R-current, whose coupling to any
operator is fixed by the Ward identity in terms of its $SU(2)_L$ spin $j$, 
\eqref{eq:qnumbers}: for unit-normalised operators
$C^{\cO\cO v^+_1}=i\,2j/\sqrt N$, which for $s_p$ and $\sigma_p$ 
is \eqref{eq:cubic} at $k_3=1$. Dropping the overall $1/N$, as in
\eqref{eq:ssVV}, the coefficient of the $v^+_1$ superblock in the $s$-channel of $\langle s^{i_1}_ps^{i_2}_p\cO_{p'}\cO_{p'}\rangle$ is therefore
$-(2j_{s_p})(2j_{\cO_{p'}})N_{s_p}N_{\cO_{p'}}$. For $\cO=\sigma$, with $2j=p'$, the
$\bH_{\bm{s}\bm{s}\bm{\sigma}\bm{\sigma}}$ of \eqref{eq:ssVV} indeed gives $-8$ at $p_i=(2,2,3,3)$ and $-15$ at $(3,3,4,4)$. For $\cO=v^-$, with $2j=p'-1$,
$\bH_{\bm{s}\bm{s}\bm{v}^-\bm{v}^-}$ gives $-6$ and $-12$, which requires $N_{v_3}=3$ and $N_{v_4}=4$, as in \eqref{eq:2pt}.

We wrote each $h_j$ as a sum of $\bU^a\bV^b\,\partial_{\bU}^m\partial_{\bV}^n\Phi(\bU,\bV)$ with $m+n\le5$ and $-4\le a,b\le3$, the class of the visible
functions, and imposed Bose symmetry, the singularity rules for $\langle\sigma\sigma v^-v^-\rangle$ at $p_i=(2,2,3,3)$ and for
$\langle v^+v^+v^+v^+\rangle$ at $(2,2,2,2)$, and the factorisation rule for $\langle\sigma\sigma v^-v^-\rangle$ at $(2,2,3,3)$, where
$\bH_{\bm{s}\bm{s}\bm{v}^-\bm{v}^-}$ has the coefficients $\frac{32}3$, $-6$, $-\frac23$ for $\sigma_2$, $v^+_1$, $v^+_3$ and $r_X=5$, 3, $-1$; the
products are the coefficients $\frac{160}3$, $-18$, $\frac23$ found above without using the couplings \eqref{eq:cubic}. The conditions are
consistent and fix the $h_j$ uniquely in this class, and the solution is \eqref{eq:wwww_M} with the same $\mu_1$ and $\mu_2$. So within this class the ansatz is not an assumption.

The same conditions at charges not used to fix the $h_j$ are then satisfied:
\begin{itemize}
	\item $\langle v^+v^+v^+v^+\rangle$ obeys the singularity rules at $p_i=(2,2,3,3)$ and $(3,3,3,3)$ in all three channels.
	\item $\langle\sigma\sigma v^-v^-\rangle$ obeys the factorisation rule at $p_i=(3,3,3,3)$, at the $s$-channel poles at $U^0$ and $U^1$, and at
	$(3,3,4,4)$ at $U^0$, $U^1$ and $U^2$. At $(3,3,4,4)$, $\bH_{\bm{s}\bm{s}\bm{v}^-\bm{v}^-}$ has the superblock
	coefficients $20$, $\frac{32}5$, $-12$, $-2$, $-\frac25$, $-10$ for $\sigma_2$, $\sigma_4$, $v^+_1$, $v^+_3$, $v^+_5$, $v^-_3$, with
	$r_X=10$, 16, 8, 4, $-4$, 4.
\end{itemize}


\begin{thebibliography}{10}
\bibitem{note:extremality}
With $p_i\leq p_{i+1}$, the degree of extremality is
$\kappa=$ $\min\big\{p_1,\tfrac12(p_1+p_2+p_3-p_4)\big\}$. There are $\kappa+1$ independent propagator structures for each $SU(2)$,
i.e.~the monomials $\prod w_{ij}^{k_{ij}}$ with $\sum_jk_{ij}=p_i$. The correlator vanishes unless $\sum_ip_i$ is even and
$p_4\leq$ $ p_1+p_2+p_3$. For the $v^\pm_p$ the degrees in $w_i$ and $\bar w_i$ differ, and $p_i$ is replaced by $2j_i$
for $SU(2)_L$ and by $2\bar\jmath_i$ for $SU(2)_R$, each ordered separately.
\bibitem{footnotechains}
In this decomposition the coefficients are built from the $\bz^2$, 
using $\Z_{ij}\Zt_{ij}=\bz_{ij}^2\,\one$ 
and $\Z_{ab}\Zt_{bc}+\Z_{bc}\Zt_{ab}=(\bz_{ac}^2-\bz_{ab}^2-\bz_{bc}^2)\,\one$.
\end{thebibliography}
\end{document}